\documentclass[journal]{IEEEtran}

\usepackage{amsmath,amsthm,amsfonts,amssymb}
\usepackage{booktabs}
\usepackage{multirow}
\usepackage{graphicx}
\usepackage{cite,soul}
\usepackage{algorithm}
\usepackage{algorithmic}
\usepackage{url,enumitem}
\setlist{itemsep=1pt,topsep=2pt,parsep=0pt}

\usepackage{xcolor}

\graphicspath{{figs/}}
\AtBeginDocument{%
  \setlength{\abovedisplayskip}{5pt plus 2pt minus 2pt}%
  \setlength{\belowdisplayskip}{5pt plus 2pt minus 2pt}%
  \setlength{\abovedisplayshortskip}{3pt plus 1pt minus 1pt}%
  \setlength{\belowdisplayshortskip}{3pt plus 1pt minus 1pt}%
}

\newcommand{\Sp}{\mathcal{S}^{+}}
\newcommand{\Cay}{\mathrm{Cay}}
\newcommand{\dmax}{d_{\max}}
\newcommand{\bterm}{b_{\mathrm{term}}}
\newcommand{\topomethod}{CayleyTopo}
\newcommand{\Gte}{\mathcal{G}_{\mathrm{TE}}}
\newcommand{\ind}{\mathbf{1}}
\newcommand{\Nphy}{N}
\newcommand{\Mtask}{M}
\newcommand{\Pelig}{P_{\mathrm{elig}}}
\newcommand{\Elig}{\mathsf{Elig}}
\newcommand{\elig}{\widehat{P}_{\mathrm{elig}}}
\newcommand{\cvar}{\overline T_{\mathrm{tail}}}

\theoremstyle{plain}
\newtheorem{thm}{Theorem}

\newtheorem{prop}{Proposition}
\newtheorem{cor}{Corollary}
\newtheorem{rem}{Remark}
\theoremstyle{definition}
\newtheorem{definition}{Definition}

\begin{document}

\title{CayleyTopo: Deadline-Aware Topology Design for LEO Satellite Networks}

\author{
Jingkai Luo,
Maojun Zhang,
Taotao Wang,
Yulin Shao

\thanks{J. Luo, M. Zhang, and Y. Shao are with the Department of Electrical and Computer Engineering, The University of Hong Kong, Hong Kong, China. T. Wang is with the College of Electronics and Information Engineering, Shenzhen University, China.
}
\thanks{This paper will be presented in part at IEEE International Conference on Computer Communications (INFOCOM) 2027, Hawaii, USA \cite{luo2027cayleystructured}.}
}

\markboth{}{}

\maketitle

\begin{abstract}
The rapid expansion of low Earth orbit (LEO) constellations and plans for orbital data centers are opening the prospect of distributed computing at constellation scale. Realizing this vision requires inter-satellite connections that support coordinated tasks within application deadlines. Topology design must therefore account for collective completion requirements despite orbital motion, intermittent links, and limited communication resources. We present \topomethod{}, a deadline-aware topology design method for gather operations, in which data from all participants must reach a common destination. Its central idea is to express the network through a compact set of shared neighbor rules in a circulant Cayley graph and select these rules to maximize the probability that an entire gather finishes before its deadline. We quantify how polar restrictions affect gather reliability and develop an offline search that evaluates complete tasks under link outages and communication contention. Simulations show on-time completion gains of 38.7 and 64.7 percentage points over Motif and a delay-optimized circulant baseline, respectively, for gathers with dispersed participants on a polar shell. \topomethod{} provides a foundation for task-aware inter-satellite topology design, supporting the development of large-scale distributed computing infrastructure in orbit.
\end{abstract}


\section{Introduction}
\label{sec:introduction}

\subsection{Background and Motivation}
\label{subsec:intro_motivation}

Low Earth orbit (LEO) satellite networks are expanding in both scale and ambition. Broadband constellations such as Starlink have established networks of thousands of satellites~\cite{starlink2025progress}, while plans for orbital data centers extend to much larger deployments. SpaceX's Starmind program, for example, envisages up to one million satellites providing computing capacity in orbit~\cite{spacex2026starmind_fcc,fcc2026starmind_order}. Connecting these growing constellations is becoming a central systems problem: their communication and computing capabilities depend on the paths that a limited set of inter-satellite links can provide.

The workloads carried by these networks are also changing. In addition to delivering broadband connectivity, satellites are increasingly being considered as platforms for processing and sharing data in orbit~\cite{denby2020orbital,bhattacherjee2020inorbit}. When a computation is distributed across satellites, communication must coordinate the work of multiple participants. For example, several satellites may process their observations locally and send the resulting representations to an aggregation satellite for joint analysis. The next stage can begin only after all required contributions arrive. This exchange is a \emph{gather}, a basic collective communication operation~\cite{mpi41gather}. For a time-sensitive application, its value depends on whether the entire operation finishes before a common deadline \cite{yang2026network}.

Supporting these workloads requires careful choices about which satellites connect directly to one another. Each satellite carries only a limited number of optical terminals; Starlink V3~\cite{starlink2026v3}, for example, uses six space lasers for inter-satellite communication. A large constellation must therefore rely on a sparse network of direct links and multi-hop routes. The choice of neighbors determines which participants can reach one another, how far their data must travel, and where concurrent transfers compete for resources. Routing and scheduling operate within these choices: they can select among available paths, but cannot supply a connection that the topology does not provide.

Designing such a topology presents three challenges. First, the number of possible neighbor assignments grows rapidly with constellation size, while the resulting configuration must remain practical to distribute and maintain. Second, provisioned links are not always available. Orbital motion changes their distances and visibility, cross-plane tracking restrictions can limit connectivity at high latitudes~\cite{handley2018starlink,bhattacherjee2019network,hu2001logical}, and otherwise feasible links may suffer outages. Third, gather completion depends on every participant. A short path for each transfer does not by itself ensure timely completion, because the transfers may compete for the same links and communication terminals.

These considerations lead to the question addressed in this paper: \emph{how should a LEO constellation allocate its limited inter-satellite connections to maximize the probability that a gather completes before its deadline?} 
This paper addresses this question with \topomethod{}.

\subsection{Related Work}
\label{subsec:intro_related}

LEO networking research has explored a range of topology and routing designs using constellation geometries motivated by systems such as Starlink and OneWeb~\cite{delportillo2019technical,handley2018starlink}. These geometries include both mid-inclination and near-polar shells, which expose connections to different orbital conditions. Common topology designs connect nearby satellites within and across planes, while motif-based designs repeat selected connection patterns throughout the constellation~\cite{walker1984satellite,handley2018starlink,bhattacherjee2019network}. Other approaches select links according to distance, traffic demand, or an optimized network objective~\cite{bhattacherjee2018space,zhang2024parameters,mollakhani2025fast,bhattacherjee2019network}. This work has established the importance of neighbor selection for propagation delay, path stretch, capacity, and load distribution. These metrics capture important aspects of satellite communication, but do not directly measure whether all transfers in a gather finish before a shared deadline.

Structured networks offer a way to manage the complexity of neighbor selection. Regular and Cayley-based designs describe many connections through a small set of common rules, providing compact configurations and useful structural properties~\cite{miller2012moore,godsil2013algebraic,davis1979circulant,gray2006toeplitz}. Such representations are well suited to exploring topology choices under a fixed degree budget. The representation alone, however, does not determine which rules best serve a particular workload or which of their links remain useful throughout an orbit. Our earlier work used cyclic generators to reduce propagation delay~\cite{luo2027cayleystructured}. The present work uses a circulant Cayley representation to select shared connection rules according to gather completion under geometric constraints, link outages, and resource contention.

Research on collective communication~\cite{rabenseifner2004reduction,thakur2005collectives,bruck1997alltoall,cao2026networked} and coflows~\cite{chowdhury2014varys} has studied the completion of groups of related transfers, including their completion times and ability to meet deadlines. Much of this work optimizes routing, bandwidth allocation, or scheduling on a given network~\cite{zhao2015rapier,shao2021federated}. Research on in-orbit processing and distributed computation provides further motivation for coordinated exchanges among satellites~\cite{denby2020orbital,bhattacherjee2020inorbit,shi2024satellite}. We bring these task-level requirements \cite{shao2024theory} into the design of the underlying inter-satellite connections. The resulting problem is to choose a compact, port-constrained topology directly for on-time gather completion under changing link availability.

\subsection{Our Contributions}
\label{subsec:intro_contributions}

This paper makes the following advances:
\begin{itemize}[leftmargin=0.4cm]
    \item We introduce \topomethod{}, a deadline-aware topology design method for LEO satellite networks. It optimizes a compact set of shared connection rules within a circulant Cayley graph to improve the probability that an entire gather completes before its deadline, subject to a fixed optical-port budget.

    \item We derive the number of connections retained under polar restrictions and a schedule-independent upper bound on gather completion under independent link outages. These results relate the allocation of within-plane and cross-plane links to task reliability and explain why participants with few available connections can limit the entire gather.

    \item We develop a gather-based scoring method that accounts for multi-hop transmission and contention for shared links and terminals. It separates failures caused by disconnection from those caused by delay, then compares topologies by on-time completion rate and, when those rates tie, tail completion time.

    \item We design an offline search that combines a candidate pool based on orbital indexing with incremental topology construction and one round of local refinement. This reduces the number of configurations evaluated while allowing early connection choices to be revised after the full topology has been assembled.
\end{itemize}

We evaluate \topomethod{} through simulations of a 648-satellite OneWeb-like polar shell and a 1,584-satellite Starlink-like mid-inclination shell, accounting for orbital geometry, link outages, and contention for communication terminals. For gathers with small payloads and dispersed participants on the polar shell, \topomethod{} meets the deadline in all held-out trials. Under the same six-port budget and scheduler, it improves on-time completion by 38.7 and 64.7 percentage points over Motif and the delay-optimized circulant baseline denoted by CircDelay, respectively.
These results demonstrate that \topomethod{} can substantially improve the reliability of deadline-constrained gathers without increasing the optical-port budget, supporting time-sensitive distributed computing in orbit.



\section{System Model and Problem Formulation}
\label{sec:system}

We consider a gather task in which a group of satellites sends its locally generated data to one satellite, called the root. The task succeeds only when the root has received every required payload and completed its processing by a deadline. Our goal is to choose the inter-satellite links (ISLs) that make such tasks most likely to succeed, subject to limited optical ports, changing link availability, and contention for communication terminals.

\subsection{Satellite Network and Link Availability}
\label{subsec:physical_model}

The network consists of a circular Walker-Delta shell~\cite{walker1984satellite} with $P$ orbital planes and $Q$ satellites per plane, giving $\Nphy=PQ$ satellites in total. We identify each satellite by its plane-slot coordinates $(p,q)\in\mathbb{Z}_P\times\mathbb{Z}_Q$ and assign it the integer label $i=pQ+q$. The satellite set is $V=\{0,1,\ldots,\Nphy-1\}$.

The first design decision is which satellites may establish direct links with one another. Each satellite has a limited number of optical ports, so the operator must select a small set of neighbors for it.

\begin{definition}[Provisioned topology]
\label{def:provisioned_topology}
The provisioned topology is an undirected graph $\overline G=(V,\overline E)$ whose edges specify the permitted ISLs. With a per-satellite optical port budget $\dmax$, it must satisfy
\begin{equation}
  \deg_{\overline G}(i)\le\dmax,\qquad \forall i\in V.
  \label{eq:degree_budget}
\end{equation}
We denote the family of topologies satisfying this budget by $\mathcal{T}(\dmax)$.
\end{definition}

The operator chooses $\overline G$ offline and retains it throughout the orbital horizon. During execution, the scheduler can use only those provisioned links that are currently available. It may assign at most {$\bterm\le\dmax$} communication terminals per satellite to a gather at any instant, counting both transmissions and receptions, including relayed traffic. Thus, $\dmax$ limits the number of provisioned neighbors, whereas $\bterm$ limits concurrent communication. A satellite may have more than $\bterm$ available links and use them at different times.

Link availability depends on the satellites' positions. Let $h$ be the orbital altitude, $\iota$ the inclination, and $F$ the Walker phasing parameter. With Earth radius $R_{\oplus}$, orbital radius $r=R_{\oplus}+h$, and reference orbital phase $\nu_0(t)$, the plane orientation and orbital phase at epoch $t$ are
\begin{equation}
  \Omega_p=\frac{2\pi p}{P},\qquad
  \nu_{p,q}(t)=\nu_0(t)+\frac{2\pi q}{Q}+\frac{2\pi Fp}{PQ}.
  \label{eq:walker_phase}
\end{equation}
The corresponding Earth-centered inertial position is
\begin{equation}
  \mathbf{r}_{p,q}(t)=R_z(\Omega_p)R_x(\iota)R_z(\nu_{p,q}(t))
  \begin{bmatrix}r&0&0\end{bmatrix}^{\mathsf{T}},
  \label{eq:sat_pos}
\end{equation}
where $R_x$ and $R_z$ are elementary rotation matrices. These positions determine each satellite's geocentric latitude $\phi_i(t)$, the link length {$L_{ij}(t)=\|\mathbf{r}_i(t)-\mathbf{r}_j(t)\|_2$}, and the one-way propagation delay $\tau_{ij}(t)=L_{ij}(t)/c$, where $c$ is the speed of light.

\begin{figure}[t]
\centering
\includegraphics[width=0.94\columnwidth]{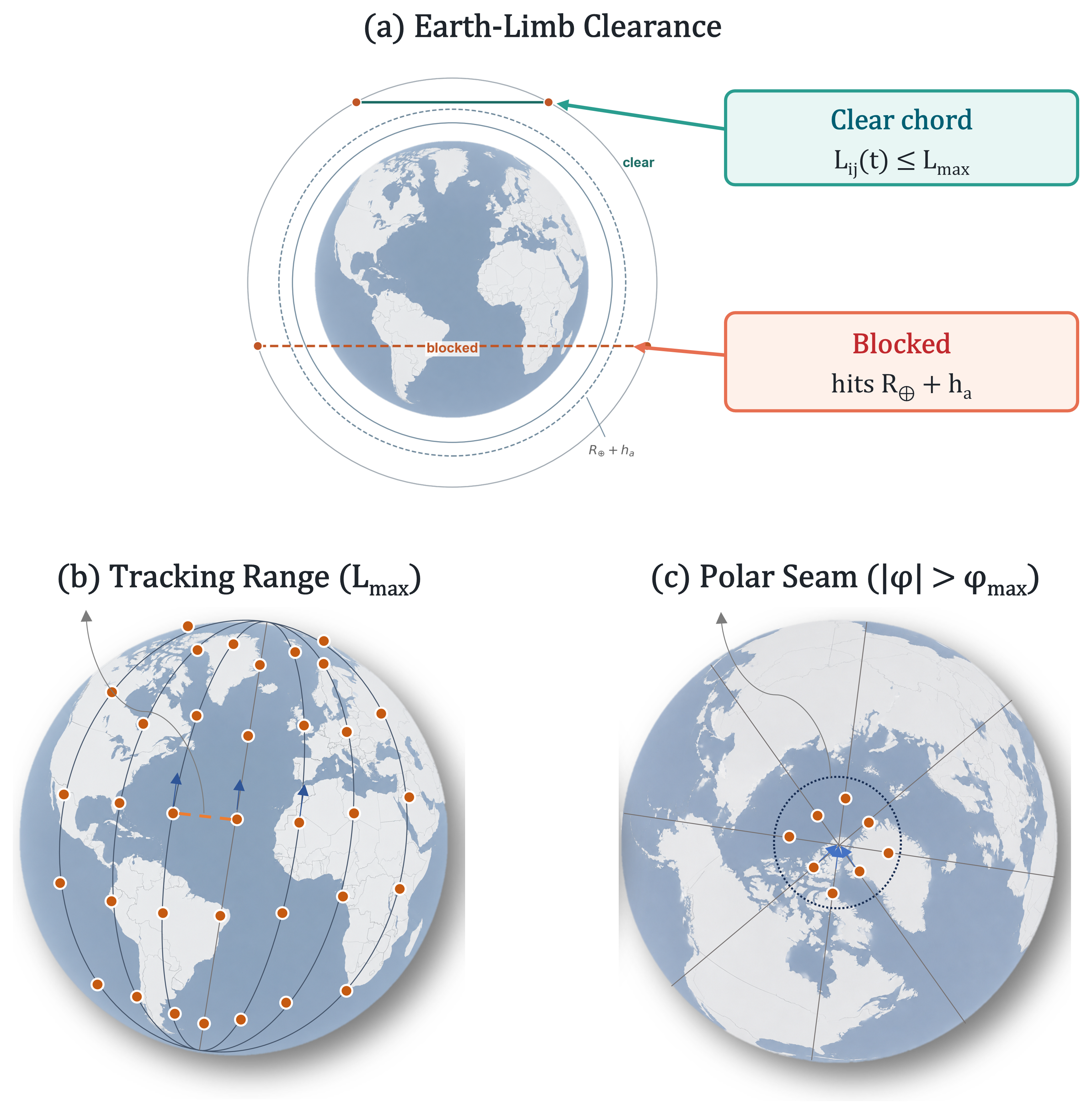}
\caption{Link-availability constraints in the model. A provisioned ISL must satisfy (a) Earth-limb clearance and (b) the maximum link range $L_{\max}$. Under (c) the polar restriction, cross-plane links are unavailable if either endpoint exceeds the latitude cutoff.}
\label{fig:leo_constraints}
\end{figure}

A provisioned link is geometrically available only when it satisfies both of the following conditions, illustrated in Fig.~\ref{fig:leo_constraints}.
\begin{enumerate}[leftmargin=*]
\item \emph{Line of sight and range.} The straight path between the satellites must clear the Earth and an atmospheric guard altitude $h_a$. We set $R_{\oplus}=6{,}371$~km and use $h_a=80$~km following~\cite{bhattacherjee2019network}. This requires $\min_{\lambda\in[0,1]}\|(1-\lambda)\mathbf{r}_i(t)+\lambda\mathbf{r}_j(t)\|_2\ge R_{\oplus}+h_a$. On a circular shell, clearance alone permits a maximum chord length of $2\sqrt{r^2-(R_{\oplus}+h_a)^2}$. Let $L_{\max}$ be this limit, reduced if necessary to respect the transceiver acquisition range. The link must satisfy
\begin{equation}
  L_{ij}(t)\le L_{\max}.
  \label{eq:range_constraint}
\end{equation}
\item \emph{Cross-plane tracking at high latitudes.} Relative satellite motion can make cross-plane tracking difficult near the poles~\cite{hu2001logical}. We model this restriction with a latitude cutoff. A link between different planes, $p_i\ne p_j$, is unavailable whenever
\begin{equation}
  \max\bigl\{|\phi_i(t)|,|\phi_j(t)|\bigr\}>\phi_{\max}.
  \label{eq:polar_seam}
\end{equation}
\end{enumerate}

Let $g_{ij}(t)$ indicate whether a link passes these geometric checks. A geometrically available link may also suffer a random outage. We represent its operational state by $z_{ij}(\omega)\in\{0,1\}$, with independent failures of probability $p_{\mathrm{out}}=\Pr[z_{ij}(\omega)=0]$ under outage realization $\omega$.

\begin{definition}[Active network]
\label{def:active_network}
At epoch $t$ and under outage realization $\omega$, the active network contains the provisioned links that are both geometrically available and operational,
\begin{equation}
\begin{aligned}
  E(t,\omega)&=\bigl\{(i,j)\in\overline E:g_{ij}(t)z_{ij}(\omega)=1\bigr\},\\
  G(t,\omega)&=(V,E(t,\omega)).
\end{aligned}
\label{eq:active_graph}
\end{equation}
\end{definition}

The active network evolves as satellites move along their orbits~\cite{casteigts2012tvg}.
The orbital periods of the two simulated shells are approximately $95.5$ and $109.3$~min, whereas the default gather deadline is $500$~ms (Section~\ref{subsec:eval_setup}).
We can therefore adopt a quasi-static approximation and evaluate each gather on a fixed snapshot $G(t,\omega)$, holding the satellite positions and the sampled outage realization constant throughout the episode.
Network variation is captured across episodes by considering multiple orbital epochs and independent outage realizations.

\subsection{Gather Tasks and Execution}
\label{subsec:gather_model}

A task involves $\Mtask\le\Nphy$ participating satellites. A placement policy $\Pi$ selects an ordered participant set $V_{\mathrm{task}}=(v_0,\ldots,v_{\Mtask-1})$. Satellites outside this set may relay messages, but contribute no payload of their own. We use three placement policies to examine how the distribution of participants affects a topology's performance.
\begin{itemize}[leftmargin=*]
\item \emph{Localized.} Starting from a randomly selected satellite $(p_0,q_0)$, we take $\Mtask$ satellites in plane-slot order. We first traverse slots $q_0,q_0+1,\ldots$ modulo $Q$ in plane $p_0$, then repeat this slot order in successive planes modulo $P$. For $\Mtask=64$, this selects one full plane and part of the next on OneWeb ($Q=36$), and spans three planes on Starlink ($Q=22$). Locality here refers to the plane-slot ordering.
\item \emph{Random.} We sample $\Mtask$ satellites uniformly without replacement from the entire shell.
\item \emph{Dispersed.} Starting from a random satellite, we repeatedly add the unselected satellite whose hop distance to the selected set is greatest~\cite{gonzalez1985clustering}, breaking ties uniformly at random. We compute these distances by multi-source breadth-first search on the zero-outage feasible graph of a fixed reference circulant. The reference remains the same across candidate topologies so that each is evaluated on identical participant sets.
\end{itemize}

For a selected task, all participants encode their local data in parallel. Each produces a payload of $B_z$ bytes after $T_{\mathrm{enc}}$ time. Payload sizes for each operating point are specified in Section~\ref{subsec:eval_setup}. The payloads are then forwarded to a root selected from the participating satellites.

To select the root, we first measure the shortest propagation delay between each pair of participants on the active network. Let $\mathcal{P}_{uv}(t,\omega)$ be the set of active paths from $u$ to $v$. Then
\begin{equation}
  T_{uv}(t,\omega;\overline G)                 
  =\min_{\pi\in\mathcal{P}_{uv}(t,\omega)}\sum_{(i,j)\in\pi}\tau_{ij}(t),
  \label{eq:shortest_delay}
\end{equation}
with $T_{uv}=\infty$ if no path exists. When all participants lie in one connected component, we choose the participant with the smallest worst-case propagation delay to the others,
\begin{equation}
  r_\star=\arg\min_{r\in V_{\mathrm{task}}}\max_{u\in V_{\mathrm{task}}}T_{ur}(t,\omega;\overline G),
  \label{eq:root_selection}
\end{equation}
breaking ties by the smallest participant index $m\in\{0,\ldots,\Mtask-1\}$. This rule uses propagation delay to choose the root. Actual completion time also depends on transmission and waiting times. If the participants occupy different connected components, the gather cannot complete.

Each non-root participant sends its $B_z$-byte payload to $r_\star$ over a multi-hop route. The fixed scheduling policy $\sigma$ determines the routes and transmission times. A hop incurs a propagation delay $\tau_{ij}(t)$ and a serialization time $8B_z/C_{\mathrm{ISL}}$, where $C_{\mathrm{ISL}}$ is the link rate. It must also wait if the link is busy or either endpoint has exhausted its $\bterm$ terminal slots. We represent this execution by a time-expanded graph $\Gte(G(t,\omega),\sigma)$~\cite{koehler2005flows}, which records when transmissions and forwarding take place.

\begin{figure}[t]
\centering
\includegraphics[width=0.98\columnwidth]{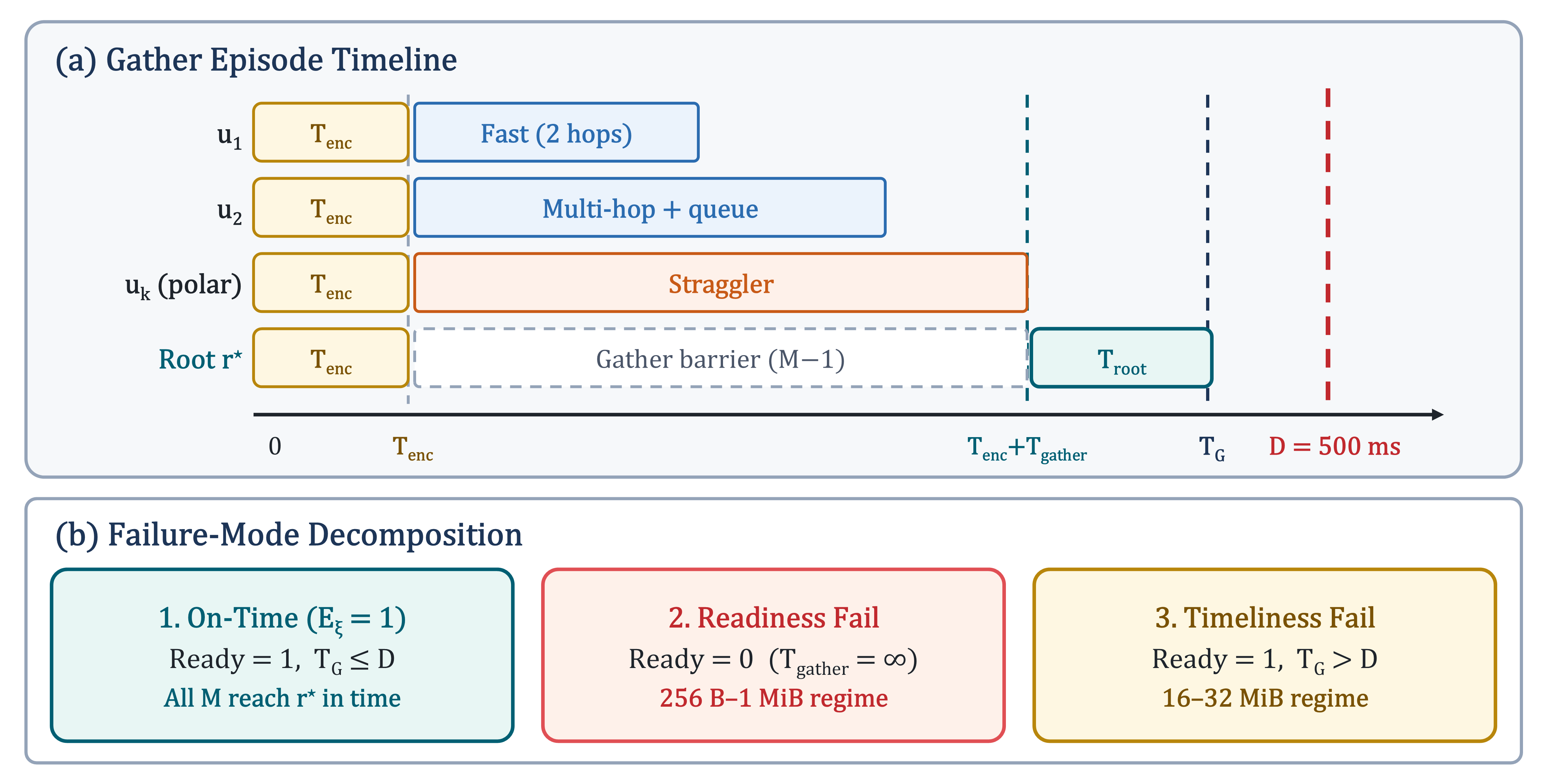}
\caption{Gather execution and completion criteria. (a) Local encoding, payload delivery, and root processing together determine completion time. (b) A gather fails if a required payload cannot reach the root or if completion exceeds the deadline.}
\label{fig:gather_timeline}
\end{figure}

A scenario $\xi=(t,\omega,V_{\mathrm{task}})\sim\mathcal{P}_{\Pi}$ specifies the orbital epoch, outages, and participants. Let $T_{\mathrm{gather}}(\xi)$ be the time from completion of local encoding until the last required payload reaches the root under $\sigma$. We set $T_{\mathrm{gather}}(\xi)=\infty$ when the gather cannot complete. After receiving all payloads, the root performs processing of duration $T_{\mathrm{root}}$. The total task completion time is therefore
\begin{equation}
  T_{\mathrm{G}}(\xi)=T_{\mathrm{enc}}+T_{\mathrm{gather}}(\xi)+T_{\mathrm{root}}.
  \label{eq:total_completion}
\end{equation}
Our evaluations use a combined computation time of $T_{\mathrm{comp}}=T_{\mathrm{enc}}+T_{\mathrm{root}}=50$~ms. Fig.~\ref{fig:gather_timeline} shows the task timeline.

\subsection{Readiness and On-Time Completion}
\label{subsec:completion_criteria}

A useful topology must allow all required payloads to reach the root and leave enough time for the task to finish. These are distinct requirements. A missing route prevents completion altogether, while long routes, serialization, or contention can cause an otherwise reachable task to miss its deadline. We use the following criteria to distinguish these outcomes.

\begin{definition}[Gather readiness and deadline eligibility]
\label{def:metrics}
For scenario $\xi$, provisioned topology $\overline G$, and scheduler $\sigma$, gather readiness indicates whether all required payloads are delivered, regardless of the deadline,
\begin{equation}
  \mathsf{Ready}_\xi(\overline G,\sigma)
  =\ind\!\bigl[T_{\mathrm{gather}}(\xi)<\infty\bigr].
  \label{eq:ready_def}
\end{equation}
Deadline eligibility additionally requires the task to finish by $D$,
\begin{equation}
  \Elig_\xi(\overline G,\sigma,D)
  =\mathsf{Ready}_\xi(\overline G,\sigma)\cdot\ind\!\bigl[T_{\mathrm{G}}(\xi)\le D\bigr].
  \label{eq:elig_def}
\end{equation}
Here, $\ind[\cdot]$ is the indicator function. Under placement policy $\Pi$, the on-time completion probability is $\Pelig(\overline G;\Pi,\sigma,D)=\Pr_{\xi\sim\mathcal{P}_{\Pi}}[\Elig_\xi=1]$.
\end{definition}

\begin{prop}[Readiness and timeliness]
\label{prop:decouple}
For fixed $\Pi$, $\sigma$, and $D$, the on-time completion probability can be written as
\begin{equation}
  \Pelig(\overline G)
  =\Pr\bigl[\mathsf{Ready}_\xi=1\bigr]
   \Pr\bigl[T_{\mathrm{G}}(\xi)\le D\mid\mathsf{Ready}_\xi=1\bigr],
  \label{eq:ready_timely_factor}
\end{equation}
where $\xi\sim\mathcal{P}_{\Pi}$. We take the second factor to be zero when the first is zero.
\end{prop}

\begin{proof}
By~\eqref{eq:elig_def}, on-time completion is the intersection of readiness and completion by $D$. The result follows from the definition of conditional probability.
\end{proof}

The first factor measures how often delivery succeeds, and the second measures how often a successful delivery also meets the task deadline. Their separation helps identify whether a topology is limited by disconnection or by communication time.

We also report the orbit-averaged fraction of epochs at which the entire shell is connected without random outages, denoted $\Pr[\mathrm{conn.}]$. At such an epoch, $G(t,\mathbf{1})$ contains all $\Nphy$ satellites in a single connected component. This diagnostic differs from task readiness, which concerns only the required participants under the sampled outages, with other satellites available as relays. A task can therefore complete within one component even when the rest of the shell is disconnected.

\subsection{Topology Design Problem}
\label{subsec:problem_formulation}

We seek a provisioned topology that maximizes the probability of completing a gather by its deadline. For each operating point, we fix the placement distribution $\Pi$, task size $\Mtask$, payload size $B_z$, deadline $D$, and terminal budget $\bterm$. We also fix the scheduling policy $\sigma$, so that the design variable is the topology itself. The resulting topology is evaluated on held-out scenarios, including other placement policies.

Let $\Sigma(\overline G,\xi)$ contain the transmission schedules on $G(t,\omega)$ that respect link capacities and per-satellite terminal limits. This feasibility condition applies to scheduled transmissions. It does not require successful delivery in every scenario, since disconnected tasks must remain in the evaluation and receive zero eligibility. The offline design problem is
\begin{equation}
\begin{aligned}
  \underset{\overline G\in\mathcal{T}(\dmax)}{\operatorname{maximize}}\quad &
  \Pelig(\overline G)\\
  \operatorname{subject\ to}\quad &
  \sigma(\xi)\in\Sigma(\overline G,\xi),\quad \xi\sim\mathcal{P}_{\Pi}.
\end{aligned}
\label{eq:main_opt}
\end{equation}

This problem presents three challenges. 
\begin{itemize}[leftmargin=0.4cm]
    \item First, a small, fixed set of neighbors must support communication across changing orbital positions and link outages. An edge that is useful at one epoch may be unavailable at another, and the port budget limits the alternatives that can be provisioned.
    \item Second, the objective concerns the arrival of every required payload. Short propagation paths alone do not determine this outcome, because payloads may compete for the same links and terminals. The topology must therefore be assessed through the execution of a complete gather.
    \item Third, the search must remain manageable as the constellation grows. Even at a fixed degree, the number of possible neighbor assignments grows rapidly with the number of satellites, and evaluating each candidate requires scheduling gathers across many scenarios. An arbitrary topology also requires up to $\mathcal{O}(\Nphy\dmax)$ entries to describe all neighbor relationships across the constellation, which must be maintained and distributed. 
\end{itemize}

These challenges motivate the structured circulant Cayley family introduced next, which provides a compact representation for topology search and deployment.

\section{Circulant Cayley Topology Design}
\label{sec:theory}

This section presents \topomethod{}, a topology design method for deadline-constrained gather in LEO constellations. \topomethod{} represents the network using a small set of shared neighbor rules and selects these rules with the goal of maximizing on-time gather completion. The design accounts for changing link availability, random outages, and contention for communication terminals.

\subsection{A Shared Rule for Selecting Neighbors}
\label{subsec:cayley_rep}

\topomethod{} uses the satellite labels $i=pQ+q$ to assign neighbors through a shared set of offsets. For each selected offset $s$, satellite $i$ connects to $i+s$ and $i-s$, with indices taken modulo $\Nphy$.
For example, in a $648$-satellite shell, the offsets $\{1,3,33\}$ give satellite $100$ the six neighbors $99$, $101$, $97$, $103$, $67$, and $133$. Every other satellite applies the same offsets to its own label. This construction is an undirected circulant Cayley graph~\cite{godsil2013algebraic}.

\begin{definition}[Generator set and circulant topology]
\label{def:generator_topology}
A positive generator set is a set of distinct offsets
\begin{equation}
  \Sp=\{s_1,\ldots,s_K\}
  \subseteq\bigl\{1,\ldots,\lfloor(\Nphy-1)/2\rfloor\bigr\}.
  \label{eq:pos_gen}
\end{equation}
Each generator $s\in\Sp$ provisions links from every satellite $i$ to $(i\pm s)\bmod\Nphy$. The resulting topology is
\begin{equation}
  \overline G(\Sp)=\Cay(\mathbb{Z}_{\Nphy},\pm\Sp),
  \label{eq:cayley_def}
\end{equation}
where $\pm\Sp=\{\pm s\bmod\Nphy:s\in\Sp\}$. Its undirected edge set is $\overline E(\Sp)=\{\{i,(i\pm s)\bmod\Nphy\}:i\in V,\ s\in\Sp\}$.
\end{definition}

The positive half-range in~\eqref{eq:pos_gen} avoids specifying the same undirected connections twice. It also excludes $\Nphy/2$ when $\Nphy$ is even, because that offset would give each satellite only one neighbor. Every retained generator therefore uses two ports per satellite.

\begin{thm}[Properties of the provisioned topology]
\label{prop:cayley_props}
For a generator set $\Sp$ of size $K$:
\begin{enumerate}[leftmargin=*]
\item \emph{Port use.} Every satellite has $2K$ provisioned neighbors, and $|\overline E(\Sp)|=K\Nphy$. The port constraint is $2K\le\dmax$; using a full even budget gives $K=\dmax/2$.
\item \emph{Compact description.} The topology is specified by $K$ integers. Given its label and $\Sp$, each satellite computes its neighbors locally. The shared topology description thus requires $\mathcal{O}(K)$ entries, compared with $\mathcal{O}(\Nphy\dmax)$ entries for an explicit network-wide neighbor list.
\item \emph{Symmetry.} Relabeling every satellite by $i\mapsto(i+a)\bmod\Nphy$ preserves adjacency. Thus, all satellites have the same structural role in the provisioned graph.
\item \emph{Connectivity.} The provisioned graph is connected if and only if $\gcd(\Nphy,s_1,\ldots,s_K)=1$. Including $s_1=1$ guarantees connectivity through a cycle that visits every satellite.
\end{enumerate}
\end{thm}

\begin{proof}
(sketch)
The generator range makes the $2K$ offsets in $\pm\Sp$ distinct and nonzero. Each satellite therefore has $2K$ neighbors, giving $K\Nphy$ undirected edges. These neighbors are computed directly from $i$ and the $K$ generators. Adding the same $a$ to both endpoints preserves their difference and hence preserves every edge, establishing symmetry. Finally, the satellites reachable from $0$ form the subgroup of $\mathbb{Z}_{\Nphy}$ generated by $\Sp$, whose size is $\Nphy/\gcd(\Nphy,s_1,\ldots,s_K)$~\cite{godsil2013algebraic}. All satellites are reachable exactly when this gcd is $1$. The generator $1$ satisfies this condition and supplies the cycle $(i,i+1\bmod\Nphy)$.
\end{proof}

\topomethod{} retains $s_1=1$ as a fixed backbone and selects the remaining generators to use the available port budget. Each selected generator assigns one additional pair of provisioned neighbors to every satellite.
The properties above concern the provisioned graph: geometric restrictions and outages can break its connectivity and symmetry, while the selected participants and root can create uneven traffic loads. The compact description also specifies only the permitted neighbors; execution still requires information about currently available links.

\subsection{Links under the Polar Restriction}
\label{subsec:polar_mechanism}

As mentioned in Section~\ref{subsec:physical_model}, links are only physically available when they satisfy the geometric constraints. 
To this end, we first give the following definition.   

\begin{definition}[Geometrically available degree]
\label{def:geometric_degree}
The outage-free geometric graph at epoch $t$ is $G_{\mathrm{geom}}(t)=G(t,\mathbf{1})$. The geometrically available degree of satellite $v\in V$ is $d_v(t)=\deg_{G_{\mathrm{geom}}(t)}(v)$, counting all geometrically available incident links, including links to relay satellites.
\end{definition}

Under the indexing $i=pQ+q$, polar survival depends on whether a generator keeps links within the same plane. A small offset ($s<Q$) usually stays within a plane, but wraps into the next plane near a slot boundary. For example, when $Q=36$, $s=3$ links satellite $10$ to $13$ within one plane, but links $34$ to $37$ across planes. One generator can therefore yield both surviving and disabled links. 
To make it clear, we have the following proposition. 

\begin{prop}[Link partition and polar degree]
\label{prop:polar_degree}
Consider $\overline G(\Sp)$ on a $P\times Q$ Walker-Delta shell ($P\ge2$), indexed by $i=pQ+q$, and let $\Sp_{\mathrm{in}}=\{s\in\Sp:s<Q\}$. Then, we have
\begin{enumerate}[leftmargin=*]
\item \emph{Link partition.} Each $s\in\Sp_{\mathrm{in}}$ produces $P(Q-s)$ within-plane edges (fraction $1-s/Q$) and $Ps$ cross-plane edges (fraction $s/Q$). Each $s\in\Sp\setminus\Sp_{\mathrm{in}}$ produces only cross-plane edges.
\item \emph{Surviving polar degree.} Suppose every within-plane link generated by $\Sp_{\mathrm{in}}$ satisfies the line-of-sight and range constraints. Then any polar satellite $i$ with coordinates $(p,q)$ and $|\phi_i(t)|>\phi_{\max}$ has geometrically available degree
\begin{equation}
  d_i(t)
  =\sum_{s\in\Sp_{\mathrm{in}}}
  \bigl(\ind[q+s<Q]+\ind[q-s\ge0]\bigr).
  \label{eq:polar_deg_exact}
\end{equation}
Averaging $d_i(t)$ uniformly over the $Q$ slot indices yields
\begin{equation}
  \overline{\deg}_{\mathrm{polar}}(\Sp)
  =2\sum_{s\in\Sp_{\mathrm{in}}}\left(1-\frac{s}{Q}\right).
  \label{eq:polar_deg_mean}
\end{equation}
\end{enumerate}
\end{prop}

\begin{proof}
For $s\in\Sp_{\mathrm{in}}$, the forward link from slot $q$ stays in plane $p$ if and only if $q+s<Q$. This holds for $Q-s$ slots, whereas the remaining $s$ slots connect to plane $(p+1)\bmod P$. Summing across all $P$ planes gives the edge counts and fractions. For $s\in\Sp\setminus\Sp_{\mathrm{in}}$, the range $Q\le s\le\lfloor(\Nphy-1)/2\rfloor$ shifts the plane index by between $1$ and $P-1$, so every edge is cross-plane. Above the latitude cutoff,~\eqref{eq:polar_seam} removes all incident cross-plane links. The surviving forward and backward links are precisely those satisfying $q+s<Q$ and $q-s\ge0$ for $s\in\Sp_{\mathrm{in}}$, yielding~\eqref{eq:polar_deg_exact}. Summing each indicator over $q\in\{0,\ldots,Q-1\}$ gives $Q-s$ links per direction, and dividing by $Q$ yields~\eqref{eq:polar_deg_mean}.
\end{proof}

\begin{figure}[t]
\centering
\includegraphics[width=0.43\textwidth]{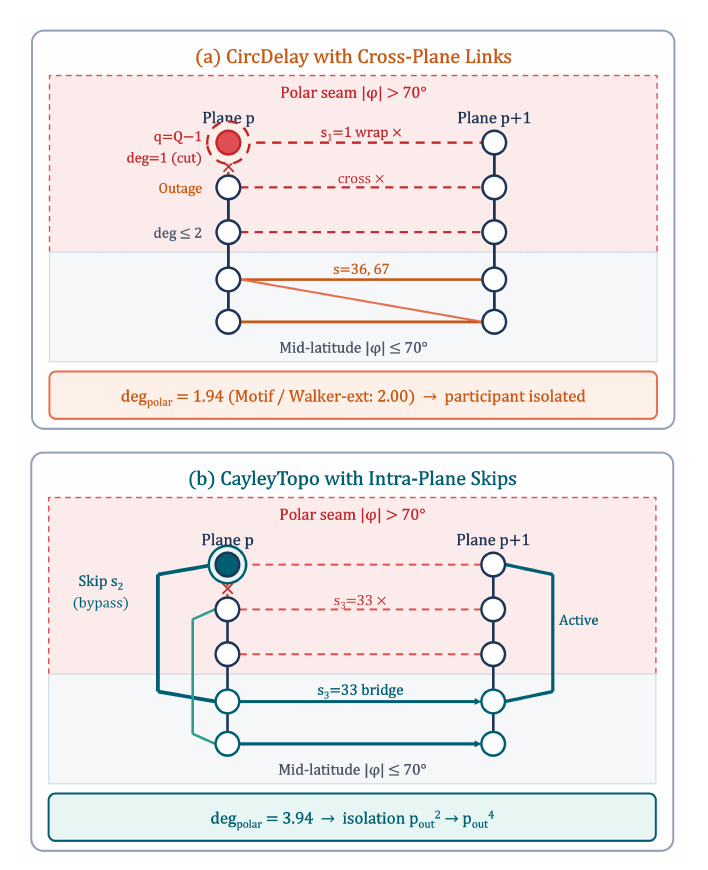}
\caption{Connectivity under the polar restriction. (a) When the additional ports serve cross-plane links, those links become unavailable at high latitudes, leaving the non-wrapping backbone links. (b) A \topomethod{} configuration with within-plane skip links retains additional neighbors and provides routes around some outages.}
\label{fig:polar_mechanism}
\end{figure}

Proposition~\ref{prop:polar_degree} reveals a trade-off in port allocation. When extra ports serve only cross-plane links ($\Sp_{\mathrm{in}}=\{1\}$), most polar satellites keep two backbone neighbors, whereas boundary satellites keep only one. Adding a short within-plane skip preserves up to two extra neighbors. For $Q=36$, adding $s=3$ raises the slot-averaged polar degree from $1.94$ to $3.78$. However, cross-plane links remain essential for moving data across planes outside the polar region. \topomethod{} therefore includes both link types in its candidate pool and lets the gather-based search in Section~\ref{sec:cayleytopo} allocate the port budget.
Figure~\ref{fig:polar_mechanism} shows these two port allocations under the polar restriction. While this analysis counts the links that survive orbital geometry, gather completion also depends on random link outages, which we analyze next.

\subsection{From Link Availability to Gather Reliability}
\label{subsec:reliability_bound}

Under random link outages, a gather with $\Mtask\ge2$ participants fails whenever any participant becomes isolated. Satellites with few available links therefore limit overall task reliability. To quantify this risk, we analyze both the expected number of isolated participants and the resulting upper bound on gather completion. Since neighboring participants share links, their isolation events are not independent. Using an independent set to decouple them, we have the following theorem.

\begin{thm}[Isolation risk and gather reliability]
\label{thm:reliability_bound}
Fix an epoch $t$, a participant set $V_{\mathrm{task}}$ of size $\Mtask\ge2$, and an independent link outage probability $p_{\mathrm{out}}\in(0,1)$. Let $X$ count the participants isolated after outages, and let $\overline d_{\mathrm{task}}(t)=\frac{1}{\Mtask}\sum_{v\in V_{\mathrm{task}}}d_v(t)$. Then, we have
\begin{enumerate}[leftmargin=*]
\item \emph{Expected number of isolated participants.} Regardless of whether participants share links,
\begin{equation}
  \mathbb{E}[X\mid t,V_{\mathrm{task}}]
  =\sum_{v\in V_{\mathrm{task}}}p_{\mathrm{out}}^{d_v(t)}
  \ge\Mtask\,p_{\mathrm{out}}^{\overline d_{\mathrm{task}}(t)}.
  \label{eq:jensen_isolation}
\end{equation}
The inequality is strict unless all participant degrees are equal. The heterogeneity ratio
\begin{equation}
  \rho_{\mathrm{J}}(t,V_{\mathrm{task}};p_{\mathrm{out}})
  =\frac{\sum_{v\in V_{\mathrm{task}}}p_{\mathrm{out}}^{d_v(t)}}
  {\Mtask\,p_{\mathrm{out}}^{\overline d_{\mathrm{task}}(t)}}\ge1
  \label{eq:jensen_ratio}
\end{equation}
measures how much unequal degrees inflate the expected isolation count relative to a uniform-degree baseline.
\item \emph{Upper bound on completion.} Let $I\subseteq V_{\mathrm{task}}$ be an independent set in $G_{\mathrm{geom}}(t)$, meaning no two satellites in $I$ share an edge. Then,
\begin{equation}
\begin{aligned}
  \Pr[\Elig_\xi=1\mid t,V_{\mathrm{task}}]
  &\le\Pr[\mathsf{Ready}_\xi=1\mid t,V_{\mathrm{task}}]\\
  &\le\prod_{v\in I}\bigl(1-p_{\mathrm{out}}^{d_v(t)}\bigr)\\
  &\le\exp\!\left(-\sum_{v\in I}p_{\mathrm{out}}^{d_v(t)}\right).
\end{aligned}
  \label{eq:is_bound}
\end{equation}
Choose $I=I(t,V_{\mathrm{task}})$ from $G_{\mathrm{geom}}(t)$ before sampling outages. Averaging over epochs and participant sets induced by $\mathcal P_{\Pi}$ gives
\begin{equation}
\begin{gathered}
  \Pelig(\overline G)
  \le\Pr[\mathsf{Ready}_\xi=1]
  \le\overline P_{\mathrm{IS}}(\overline G;p_{\mathrm{out}}),\\
  \overline P_{\mathrm{IS}}(\overline G;p_{\mathrm{out}})
  \triangleq\mathbb{E}_{t,V_{\mathrm{task}}}
  \!\left[\prod_{v\in I}
  \bigl(1-p_{\mathrm{out}}^{d_v(t)}\bigr)\right].
\end{gathered}
  \label{eq:is_bound_ens}
\end{equation}
\end{enumerate}
\end{thm}

\begin{proof}
Satellite $v$ is isolated if and only if all $d_v(t)$ incident links fail, which occurs with probability $p_{\mathrm{out}}^{d_v(t)}$. By linearity of expectation, summing over $v\in V_{\mathrm{task}}$ gives $\mathbb{E}[X\mid t,V_{\mathrm{task}}]$. Since $p_{\mathrm{out}}^d$ is strictly convex in $d$ for $0<p_{\mathrm{out}}<1$, Jensen's inequality gives~\eqref{eq:jensen_isolation}, with equality only when all degrees are equal, and hence~\eqref{eq:jensen_ratio}.

Readiness requires all participants to lie in one connected component. With $\Mtask\ge2$, no participant, including those in $I$, can be isolated. Because no edge joins two vertices in $I$, their incident links are disjoint and fail independently. Their non-isolation events are therefore mutually independent, giving the product in~\eqref{eq:is_bound}. The remaining inequalities follow from $\Elig_\xi\le\mathsf{Ready}_\xi$ and $1-x\le e^{-x}$. Taking the expectation over $(t,V_{\mathrm{task}})$ yields~\eqref{eq:is_bound_ens}.
\end{proof}

Theorem~\ref{thm:reliability_bound} shows why mean degree alone can be misleading. Consider four participants. If each has degree $4$, the expected isolation count is $4p_{\mathrm{out}}^4$. If two have degree $2$ and two have degree $6$, the mean is still $4$, but the expectation rises to $2p_{\mathrm{out}}^2+2p_{\mathrm{out}}^6$. Extra links on well-connected satellites therefore cannot compensate for participants with few links.

\begin{cor}[Effect of unequal degrees in the polar region]
\label{cor:polar_bottleneck}
Under the polar restriction in Proposition~\ref{prop:polar_degree}, when polar participants retain fewer links than non-polar ones (e.g., $d_v(t)\le2$ when $\Sp_{\mathrm{in}}=\{1\}$), the expected number of isolated participants strictly exceeds $\Mtask\,p_{\mathrm{out}}^{\overline d_{\mathrm{task}}(t)}$. Moreover,~\eqref{eq:is_bound_ens} gives a schedule-independent upper bound on both readiness and on-time completion.
\end{cor}

\begin{rem}[Computing and interpreting the bound]
\label{rem:bound_tightness}
Any independent set $I$ yields a valid bound in \eqref{eq:is_bound_ens}. We construct $I$ greedily by visiting participants in ascending order of $d_v(t)$ and adding a satellite if none of its neighbors in $G_{\mathrm{geom}}(t)$ is already selected. This prioritizes low-degree nodes with high isolation risk, though it need not yield the tightest bound.

Moreover, the bound captures only single-node isolation. Two link failures can disconnect a chain of satellites from the rest of the task without isolating any individual satellite in that chain. Such group disconnections can push readiness below $\overline P_{\mathrm{IS}}$, and deadline misses can reduce on-time completion further (evaluated in Section~\ref{subsec:eval_polar}).
\end{rem}

Proposition~\ref{prop:polar_degree} and Corollary~\ref{cor:polar_bottleneck} show why preserving extra within-plane links at polar satellites improves gather reliability, while providing an analytical benchmark for any topology. However, as \eqref{eq:is_bound_ens} ignores routing, contention, and deadlines, \topomethod{} selects generators using simulated on-time completion. Before presenting that search, we first construct a compact candidate pool of generators.

\subsection{Candidate Generator Pool Construction}
\label{subsec:candidate_pool}

\topomethod{} chooses its additional generators from a restricted candidate pool to keep the number of gather evaluations manageable. We construct this pool from the plane--slot indexing, retaining within-plane skips, links to nearby planes, and jumps between more distant planes. The backbone generator $s_1=1$ remains fixed outside the pool.

Because an undirected generator uses both $+s$ and $-s$, we map each offset $x$ to the representative $\mathrm{can}(x)=\min\{x\bmod\Nphy,\;\Nphy-(x\bmod\Nphy)\}$. We then collect two sets:
\begin{itemize}[leftmargin=*]
\item \emph{Cross-plane jumps.} An offset $mQ$ connects the same slot index in planes separated by $m$. We include
\begin{equation}
  \mathcal C_{\mathrm{plane}}
  =\bigl\{\mathrm{can}(mQ):
  m=1,\ldots,\lfloor(P-1)/2\rfloor\bigr\}.
  \label{eq:c_plane}
\end{equation}
\item \emph{Within-plane skips and nearby-plane links.} Offsets up to $2Q$ include skips within a plane and links that cross one or two plane boundaries in the indexing. We include
\begin{equation}
  \mathcal C_{\mathrm{diag}}
  =\bigl\{\mathrm{can}(s):s=2,\ldots,2Q\bigr\}.
  \label{eq:c_diag}
\end{equation}
\end{itemize}

After removing duplicates, the fixed backbone, and the offsets incompatible with the two-port generator representation, the candidate pool is
\begin{equation}
  \mathcal C_{\mathrm{phys}}
  =\bigl(\mathcal C_{\mathrm{plane}}\cup\mathcal C_{\mathrm{diag}}\bigr)
  \setminus\bigl(\{0,1\}\cup\{\Nphy/2\}\bigr),
  \label{eq:c_phys}
\end{equation}
where $\Nphy/2$ is excluded only when it is an integer. The pool provides candidates for both preserving connectivity within a plane and moving data between planes.

Pool membership specifies which offsets the search will consider. It does not establish whether their links are physically available. The pool depends on $(P,Q)$; the line-of-sight, range, and latitude checks from Section~\ref{subsec:physical_model} are applied to each candidate topology at every evaluated epoch. We therefore treat~\eqref{eq:c_phys} as a restricted search space informed by the orbital indexing, without claiming that every excluded offset is infeasible.

\begin{rem}[Size of the candidate pool]
\label{rem:pool_reduction}
For the OneWeb-like shell ($P=18$, $Q=36$, $\Nphy=648$), the pool contains $77$ candidates, compared with $322$ non-backbone offsets in the full positive half-range, a reduction of $76.1\%$. For the Starlink-like shell ($P=72$, $Q=22$, $\Nphy=1584$), it contains $76$ candidates instead of $790$, a reduction of $90.4\%$.
\end{rem}

The output of \topomethod{} is a provisioned topology $\overline G({\Sp}^\star)$, where ${\Sp}^\star$ contains the backbone and $K-1$ generators selected from $\mathcal C_{\mathrm{phys}}$. Section~\ref{sec:cayleytopo} describes how candidate sets are evaluated through gather execution and selected using their on-time completion performance.

\section{Topology Search and Gather Scheduling}
\label{sec:cayleytopo}

\topomethod{} selects a topology by testing how well candidate generator sets support complete gather tasks. For each candidate, we construct the active network in each scenario, schedule the payloads, and check whether the task finishes by its deadline. These outcomes guide an offline search that first adds generators one at a time and then revisits one of those choices. We use the same scheduling policy for every candidate so that the search evaluates changes to the topology under a common execution model.

\subsection{Scoring a Candidate Topology}
\label{subsec:surrogate}

We evaluate each candidate on a fixed validation set $\Xi_{\mathrm{val}}$ of scenarios as defined in Section~\ref{subsec:gather_model}. For every scenario $\xi\in\Xi_{\mathrm{val}}$, the gather scheduler in Section~\ref{subsec:scheduler} returns readiness, total completion time $T_{\mathrm G}(\xi)$, and link traffic $W_\xi$.

Our primary criterion is the fraction of tasks that finish on time. For a candidate $\Sp\subseteq\mathcal C_{\mathrm{phys}}\cup\{1\}$ containing the backbone, this fraction is
\begin{equation}
  \elig(\Sp;\Pi,\sigma,D)
  =\frac{1}{|\Xi_{\mathrm{val}}|}
  \sum_{\xi\in\Xi_{\mathrm{val}}}
  \Elig_\xi\bigl(\overline G(\Sp),\sigma,D\bigr).
  \label{eq:elig_est}
\end{equation}
Tasks that are disconnected or finish after $D$ both contribute zero.

Several candidates may achieve the same on-time completion rate, particularly when the validation tasks are relatively easy. We distinguish these candidates by examining their slowest completed tasks. This tail-focused criterion is related to conditional value-at-risk (CVaR)~\cite{rockafellar2000cvar}. Let $\Xi_{\mathrm{ready}}(\Sp)=\{\xi\in\Xi_{\mathrm{val}}:\mathsf{Ready}_\xi=1\}$. We define the empirical tail completion time $\cvar(\Sp)$ as the mean of the largest $\max\{1,\lceil0.05|\Xi_{\mathrm{ready}}(\Sp)|\rceil\}$ values of $T_{\mathrm G}(\xi)$ in this set. For example, if $100$ tasks complete, we average the completion times of the slowest five. Completed tasks that miss the deadline remain in this calculation. If no task completes, we set $\cvar(\Sp)=\infty$.

We also account for traffic spent on tasks that miss the deadline. Let $W_\xi$ be the total link byte-hops in a scenario: forwarding a $B_z$-byte payload across $h$ links contributes $B_zh$. The average traffic associated with unsuccessful tasks is
\begin{equation}
  \bar{W}_{\mathrm{miss}}(\Sp)
  =\frac{1}{|\Xi_{\mathrm{val}}|}
  \sum_{\xi\in\Xi_{\mathrm{val}}}
  W_\xi(1-\Elig_\xi).
  \label{eq:waste_def}
\end{equation}
The scheduler lets reachable tasks finish even after the deadline, so this quantity includes their complete transmission traces. Disconnected tasks are rejected before transmission and contribute $W_\xi=0$.

\begin{definition}[Topology score]
\label{def:topology_score}
Candidates are compared using
\begin{equation}
\begin{aligned}
  q_{\mathrm{elig}}(\Sp)
  =\bigl(&\elig(\Sp),\;-\cvar(\Sp),\\
         &-\bar{W}_{\mathrm{miss}}(\Sp),\;-|\overline E(\Sp)|\bigr).
\end{aligned}
  \label{eq:q_elig}
\end{equation}
The comparison is lexicographic: a higher on-time completion rate takes priority; ties are resolved by a shorter tail completion time, then less wasted traffic, and finally fewer provisioned links. A later criterion is used only when all preceding criteria tie.
\end{definition}

This ordering ensures that a shorter conditional tail time cannot compensate for a lower on-time completion rate. The tail statistic remains conditional on readiness, however, so it does not measure reliability by itself. Its role is to distinguish candidates that agree on the primary objective. This distinction matters in our OneWeb search, where $28$ of the $76$ candidates at the second addition step complete every validation task on time. Section~\ref{subsec:eval_generalization} examines whether the tail-based choice improves performance on held-out tasks with tighter deadlines or different placements. The final edge-count criterion has no effect when comparing candidates with the same number of generators, since each has $K\Nphy$ edges; it allows the same score to compare candidates of different degrees.

For comparison, CircDelay searches the same generator pool using the propagation-delay objective of our earlier work~\cite{luo2027cayleystructured}. At design epoch $t_0=0.12\,T_{\mathrm{orb}}$, where $T_{\mathrm{orb}}$ is the orbital period, it evaluates the outage-free geometrically available graph from a sampled set $V_{\mathrm{src}}$ of $48$ source satellites. Its score is
\begin{equation}
  q_{\mathrm{delay}}(\Sp)
  =-\max_{u\in V_{\mathrm{src}}}\max_{v\in V}
  T_{uv}\bigl(t_0,\mathbf 1;\overline G(\Sp)\bigr).
  \label{eq:q_delay}
\end{equation}
Any unreachable source--destination pair gives a score of $-\infty$. This comparison evaluates a different design objective within the same topology family.




\subsection{Scheduling a Gather on an Active Network}
\label{subsec:scheduler}

Given an active network $G(t,\omega)$, Algorithm~\ref{alg:gather_sched} computes the gather completion time and link traffic for each scenario. It accounts for both multi-hop paths and queueing delays at shared links and terminals. For example, a relay with two terminal slots must delay a third simultaneous transfer even over an idle link. Specifically, the scheduler first fixes shortest-delay routes and a scheduling order, then reserves link and terminal slots hop by hop.

First, the scheduler checks whether all participants lie in one connected component of $G(t,\omega)$. If not, the gather is infeasible and the algorithm returns $\mathsf{Ready}=0$, $\Elig=0$, $T_{\mathrm G}=\infty$, and $W_\xi=0$. Otherwise, it runs Dijkstra's algorithm~\cite{dijkstra1959note} to select the root $r_\star$ via~\eqref{eq:root_selection} and assigns each non-root participant $u$ a shortest-delay route $P_u$. Because longer routes traverse more potential bottlenecks, we schedule payloads in decreasing order of hop count $|P_u|$. This ordering is a heuristic rather than an optimal schedule, but it still allows concurrent transfers on disjoint resources.

\begin{figure}[t]
\centering
\includegraphics[width=0.94\columnwidth]{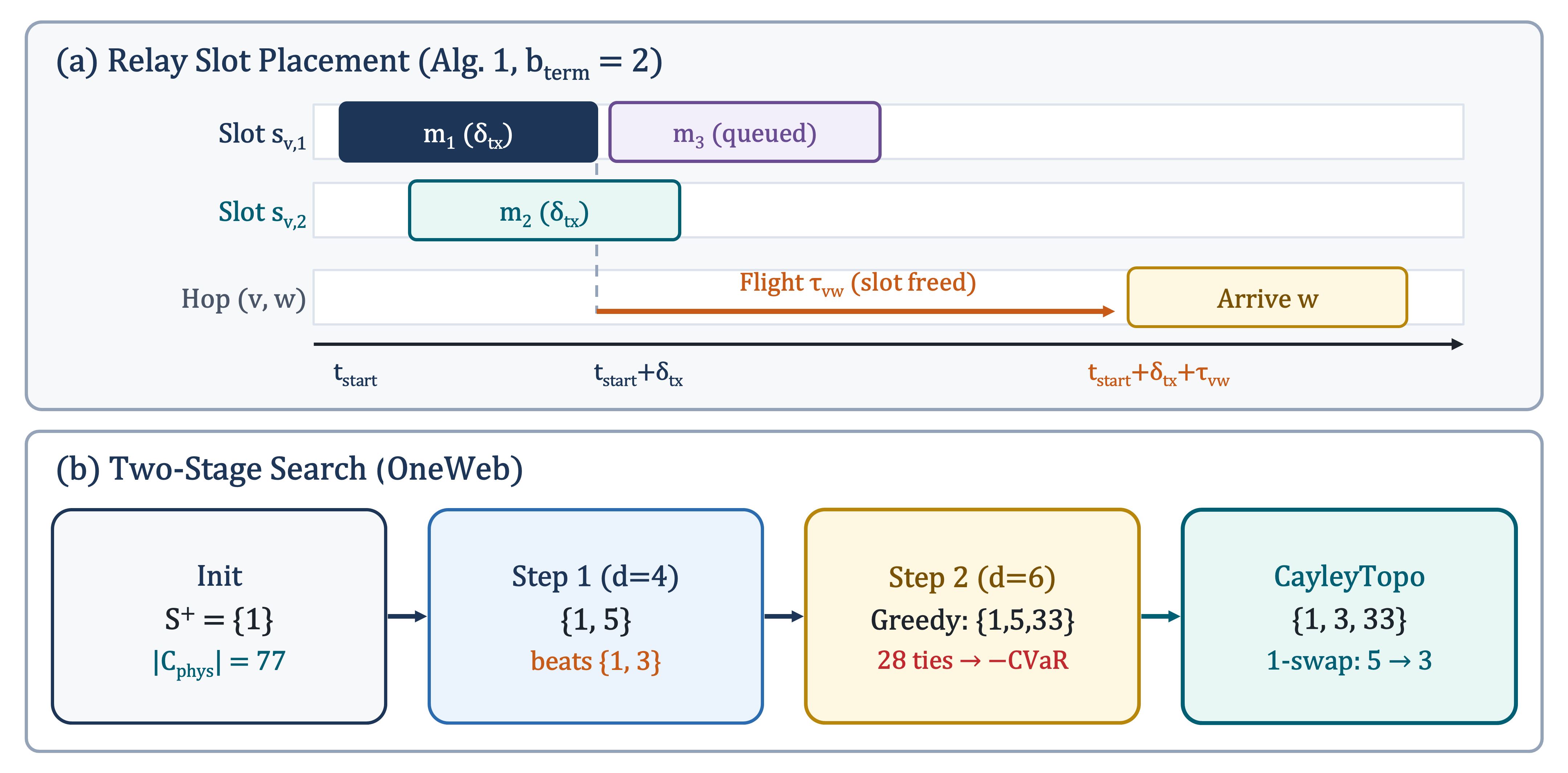}
\caption{Gather evaluation and topology search. (a) Payloads sharing a relay wait for available terminal slots; the example uses $\bterm=2$. (b) The OneWeb search first adds generators to the backbone, then improves the resulting set by replacing one generator.}
\label{fig:sched_search}
\end{figure}

Next, the scheduler reserves resources hop by hop using availability timestamps initialized to zero at the end of local encoding. Each undirected link $\{i,j\}$ maintains one half-duplex timestamp $f_{\{i,j\}}$ shared by both directions, and each satellite $v$ maintains $\bterm$ terminal-slot timestamps $s_{v,1},\ldots,s_{v,\bterm}$. When a payload reaches $i$ at $t_{\mathrm{cur}}$ for hop $(i,j)$, it waits until the link and one terminal slot at each endpoint are free. With serialization duration $\delta_{\mathrm{tx}}=8B_z/C_{\mathrm{ISL}}$, transmission therefore starts at
\begin{equation}
  t_{\mathrm{start}}
  =\max\bigl\{t_{\mathrm{cur}},\;f_{\{i,j\}},\;
  \min_k s_{i,k},\;\min_k s_{j,k}\bigr\}.
  \label{eq:hop_start}
\end{equation}
The link and the earliest-available endpoint slots are occupied only during serialization, so their timestamps advance to $t_{\mathrm{start}}+\delta_{\mathrm{tx}}$. While the payload propagates, those resources are free for other transfers, and the payload reaches $j$ at $t_{\mathrm{start}}+\delta_{\mathrm{tx}}+\tau_{ij}(t)$. Reservations are appended after the latest timestamp on each resource rather than placed into earlier gaps, as shown in Fig.~\ref{fig:sched_search}(a).

After scheduling all hops, the latest arrival gives $T_{\mathrm{gather}}$, adding $T_{\mathrm{comp}}$ yields $T_{\mathrm G}$, and summing $B_z$ over all hops yields $W_\xi$. Checking the deadline $D$ only afterward lets one trace serve multiple deadlines while preserving the full traffic of late gathers. Because the offline search in Section~\ref{subsec:search_alg} invokes Algorithm~\ref{alg:gather_sched} across many candidates and scenarios, low runtime is essential. With binary heaps, the $\Mtask$ shortest-path runs take $\mathcal O(\Mtask(\Nphy+|E|)\log\Nphy)$ time and sorting the payloads takes $\mathcal O(\Mtask\log\Mtask)$ time. Letting $H=\sum_{u\ne r_\star}|P_u|$ denote the total scheduled hops, scanning terminal slots takes $\mathcal O(\bterm H)$ time. Since simple routes satisfy $H\le(\Mtask-1)(\Nphy-1)$, each evaluation runs in polynomial time.

\begin{algorithm}[t]
\caption{Gather scheduling with link and terminal reservations}
\label{alg:gather_sched}
\begin{algorithmic}[1]
\REQUIRE active graph $G(t,\omega)$ with delays $\tau_{ij}(t)$; participants $V_{\mathrm{task}}$; payload $B_z$; link rate $C_{\mathrm{ISL}}$; terminal budget $\bterm$; computation time $T_{\mathrm{comp}}$; deadline $D$.
\IF{$V_{\mathrm{task}}$ is not contained in one connected component of $G(t,\omega)$}
  \RETURN $(\mathsf{Ready}=0,\;\Elig=0,\;T_{\mathrm G}=\infty,\;W=0)$.
\ENDIF
\STATE compute shortest-delay distances between all participants.
\STATE select root $r_\star$ using~\eqref{eq:root_selection}.
\STATE assign a shortest-delay path $P_u$ from each $u\ne r_\star$ to the root.
\STATE initialize every link and terminal-slot timestamp to zero.
\STATE $\delta_{\mathrm{tx}}\leftarrow8B_z/C_{\mathrm{ISL}}$.
\FOR{each non-root participant $u$ in decreasing hop count $|P_u|$}
  \STATE $t_{\mathrm{cur}}\leftarrow0$.
  \FOR{each hop $(i,j)$ on $P_u$}
    \STATE $k_i\leftarrow\arg\min_k s_{i,k}$;\; $k_j\leftarrow\arg\min_k s_{j,k}$.
    \STATE $t_{\mathrm{start}}\leftarrow\max\{t_{\mathrm{cur}},f_{\{i,j\}},s_{i,k_i},s_{j,k_j}\}$.
    \STATE $f_{\{i,j\}}\leftarrow t_{\mathrm{start}}+\delta_{\mathrm{tx}}$.
    \STATE $s_{i,k_i}\leftarrow t_{\mathrm{start}}+\delta_{\mathrm{tx}}$;\; $s_{j,k_j}\leftarrow t_{\mathrm{start}}+\delta_{\mathrm{tx}}$.
    \STATE $t_{\mathrm{cur}}\leftarrow t_{\mathrm{start}}+\delta_{\mathrm{tx}}+\tau_{ij}(t)$.
  \ENDFOR
  \STATE $t_{\mathrm{del}}(u)\leftarrow t_{\mathrm{cur}}$.
\ENDFOR
\STATE $T_{\mathrm{gather}}\leftarrow\max(\{0\}\cup\{t_{\mathrm{del}}.(u):u\ne r_\star\})$.
\STATE $T_{\mathrm G}\leftarrow T_{\mathrm{comp}}+T_{\mathrm{gather}}$.
\STATE $W\leftarrow\sum_{u\ne r_\star}B_z|P_u|$;\; $\Elig\leftarrow\ind[T_{\mathrm G}\le D]$.
\RETURN $(\mathsf{Ready}=1,\;\Elig,\;T_{\mathrm G},\;W)$
\end{algorithmic}
\end{algorithm}

\subsection{Two-Stage Generator Search}
\label{subsec:search_alg}

The search uses these scenario evaluations to choose a full generator set. We start with the mandatory backbone $\Sp=\{1\}$ and a budget of $K=\dmax/2$ generators for an even port budget. The search first builds a set one generator at a time. It then considers replacing one selected generator while keeping the others fixed. Figure~\ref{fig:sched_search}(b) shows the two stages for the OneWeb configuration.

\emph{Stage 1: Add the best available generator.}
At each step, we evaluate $\Sp\cup\{s\}$ for every unused $s\in\mathcal C_{\mathrm{phys}}$ and retain the addition with the highest score. We repeat until $|\Sp|=K$. For \topomethod{}, every comparison uses $q_{\mathrm{elig}}$ on the same validation set. If the pool has $C=|\mathcal C_{\mathrm{phys}}|$ candidates, this stage requires $(K-1)C-\binom{K-1}{2}$ candidate evaluations, or $\mathcal O(KC)$. With $K=3$ and $C=77$, it evaluates $77$ possible first additions and $76$ second additions, for $153$ evaluations in total.

\emph{Stage 2: Reconsider one selected generator.}
A generator chosen early may be a good companion to the backbone but a weaker choice once other generators have been added. We therefore examine every set obtained by replacing one non-backbone generator with one unused candidate. The replacement neighborhood is
\[
\begin{aligned}
  \mathcal N_1(\Sp)=\bigl\{&
  (\Sp\setminus\{s_{\mathrm{old}}\})\cup\{s_{\mathrm{new}}\}:\\
  &s_{\mathrm{old}}\in\Sp\setminus\{1\},\quad
  s_{\mathrm{new}}\in\mathcal C_{\mathrm{phys}}\setminus\Sp
  \bigr\}.
\end{aligned}
\]
We evaluate the entire neighborhood around the set produced by Stage 1 and accept its highest-scoring member only if it strictly improves the incumbent. Thus, the stage makes at most one replacement. It considers $(K-1)(C-K+1)$ neighboring sets, again $\mathcal O(KC)$, when refinement is enabled and $K\ge3$.

In the OneWeb search, Stage 1 selects $\{1,5,33\}$. Stage 2 evaluates $150$ neighboring sets and replaces $5$ with $3$, giving $\{1,3,33\}$. Evaluating the neighborhood together with the incumbent took $275$~s on six CPU cores. These results illustrate why revisiting an early choice can help after the full port budget has been allocated.

We limit refinement to one pass to control offline computation. Further improvements may remain after this pass. In the same OneWeb example, a second pass would select $\{1,3,35\}$ and reduce validation tail completion time from $235.1$ to $219.2$~ms. The reported method uses the single-pass result, and Section~\ref{subsec:eval_generalization} evaluates its effect on held-out tasks. For the Starlink shell, which does not enter the modeled polar region, Stage 1 selects $\{1,21,22\}$; this set achieves $100\%$ on-time completion across the evaluated placement policies.

All generator selection takes place offline. Once the final set is chosen, each satellite receives the same $K$ integers and computes its provisioned neighbors from its label. During a gather, the scheduler uses the currently active links and respects the $\bterm$ concurrency limit. It does not rerun the topology search or change the provisioned neighbor set.

\section{Performance Evaluation}
\label{sec:evaluation}

We evaluate whether \topomethod{} improves the probability that a gather finishes on time under a fixed port budget. We first compare the selected topologies on the default workload and then increase the payload size to distinguish failures caused by disconnection from failures caused by delay. The remaining experiments examine why the topologies differ and how sensitive the results are to the workload and design choices. 

\subsection{Evaluation Setup}
\label{subsec:eval_setup}

We simulate two Walker--Delta shells with different inclinations~\cite{encino2026comparison}. The OneWeb-like shell has $18$ planes with $36$ satellites each ($\Nphy=648$), an altitude of $1{,}200$~km, an inclination of $87.9^\circ$, and $L_{\max}=7{,}925.8$~km. It regularly enters the region above the modeled $70^\circ$ latitude cutoff. The Starlink-like shell has $72$ planes with $22$ satellites each ($\Nphy=1{,}584$), an altitude of $550$~km, an inclination of $53^\circ$, and $L_{\max}=5{,}013.9$~km. It never reaches the cutoff. We use OneWeb and Starlink as shorthand for these simulated shells below.

The two shells provide contrasting operating environments, but also differ in size and altitude. To isolate the effect of the latitude cutoff, we additionally replay the same OneWeb scenarios with only that restriction disabled. The default cutoff follows \cite{hu2001logical}. We provision six ports per satellite ($\dmax=6$, or $K=3$ generators), using the Starlink V3 laser configuration as a hardware reference~\cite{starlink2026v3}. By default, at most $\bterm=4$ terminals per satellite can serve the gather concurrently. We vary this limit over $\{2,3,4,6\}$ at six provisioned ports. The concurrency limit represents restricted access to communication resources; competing traffic is not simulated explicitly.

The default task uses $\Mtask=64$ participants, independent link outages with probability $p_{\mathrm{out}}=5\%$, and a modeled link rate of $10$~Gbit/s. Each participant sends $256$~B, keeping serialization time small so that the initial comparison emphasizes connectivity. We then increase the payload to $32$~MiB to examine transmission and contention costs. The $500$-ms deadline includes $17.5$~ms of local encoding and $32.5$~ms of root processing. These are synthetic workload parameters; the experiments evaluate the communication stage with a modeled computation budget rather than benchmark a particular LLM. Table~\ref{tab:protocol} summarizes the settings.

\begin{table}[t]
\centering
\caption{Default simulation settings and parameter sweeps.}
\label{tab:protocol}
\setlength{\tabcolsep}{3.5pt}
\footnotesize
\resizebox{\columnwidth}{!}{%
\begin{tabular}{ll}
\toprule
Parameter & Default setting (and swept range) \\
\midrule
Shells ($\Nphy$) & OneWeb ($648$, $87.9^\circ$), Starlink ($1{,}584$, $53^\circ$) \\
Port budget $\dmax$ & $6$ ISLs/sat (swept: $4, 6, 8$) \\
Concurrency $\bterm$ & $4$ concurrent (swept: $2, 3, 4, 6$) \\
Polar seam $\phi_{\max}$ & $70^\circ$ (counterfactual: $91^\circ$ OFF) \\
ISL rate / compute & $10$~Gbit/s / $50$~ms modeled ($17.5 + 32.5$~ms) \\
Participants $\Mtask$ & $64$ (localized, random, dispersed) \\
Payload $B_z$ & $256$~B (swept: $1, 8, 16, 32$~MiB) \\
Outage rate $p_{\mathrm{out}}$ & $5\%$ independent (swept: $0\%$--$20\%$) \\
Deadline $D$ & $500$~ms (replayed at $200, 350, 500$~ms) \\
Val.\ / confirm banks & Seeds $\{10,11\}$ ($70$ sc.) / $\{12\text{--}34\}$ ($690$; nested $300/150$) \\
\bottomrule
\end{tabular}}
\end{table}

\subsubsection{Compared topologies}
At the default budget, the circulant designs, Walker-ext, and Motif give every satellite six provisioned neighbors. Shortest-Link and SA allow at most six. The compared designs are:
\begin{itemize}[leftmargin=*,itemsep=1pt,topsep=2pt]
\item \emph{\topomethod{}.} The deadline-aware search selects $\Sp=\{1,3,33\}$ on OneWeb and $\{1,21,22\}$ on Starlink. Both are selected using only the $70$ localized validation scenarios.
\item \emph{CircDelay.} This comparison uses the same generator pool but selects generators with the snapshot propagation-delay objective in~\eqref{eq:q_delay}. It produces $\{1,36,67\}$ on OneWeb and $\{1,22,43\}$ on Starlink.
\item \emph{Walker-ext.} This grid-based design uses the plane--slot offsets $\{(\pm1,0),(0,\pm1),(\pm2,0)\}$~\cite{walker1984satellite,handley2018starlink}.
\item \emph{Motif.} This design repeats a connection pattern selected to minimize snapshot city-pair delay at $t_0$~\cite{bhattacherjee2019network}. At six ports, its offsets are $\{(0,\pm1),(\pm1,0),(\pm1,\mp1)\}$ on OneWeb and $\{(0,\pm1),(\pm1,0),(\pm4,\mp1)\}$ on Starlink. The OneWeb port sweep uses $\{(0,\pm1),(\pm1,0)\}$ at four ports and adds the other diagonal pair $(\pm1,\pm1)$ to the six-port pattern at eight ports.
\item \emph{Shortest-Link and SA.} These are unstructured snapshot-delay heuristics. Shortest-Link greedily selects short physical links; SA uses simulated annealing~\cite{kirkpatrick1983optimization}.
\end{itemize}

\subsubsection{Measurements and scenario sets}
Our primary metric is the observed on-time completion rate $\elig$. We report the following accompanying measurements to distinguish the causes and costs of failure:
\begin{itemize}[leftmargin=*,itemsep=1pt,topsep=2pt]
\item \emph{Readiness.} The fraction of scenarios in which all participants deliver their payloads, regardless of the deadline.
\item \emph{Tail completion time.} The ready-conditioned tail mean $\cvar$ defined in Section~\ref{subsec:surrogate}, which averages the slowest approximately $5\%$ of completed tasks, including late tasks.
\item \emph{Traffic.} Mean total link byte-hops, accounting for each payload's size and number of forwarding hops.
\item \emph{Shell-wide connectivity.} $\Pr[\mathrm{conn.}]$, the fraction of $24$ evenly spaced orbital epochs at which the entire shell is connected without random outages. This differs from readiness, which concerns a particular participant set under outages.
\end{itemize}
Tail times are conditional on delivery, so different topologies can contribute different sets of completed tasks. We interpret them together with readiness and on-time completion.

Generator selection uses seeds $\{10,11\}$, each with five phases and seven outage traces per phase, for $70$ validation scenarios. The held-out confirmation set uses seeds $\{12,\ldots,34\}$, each with ten phases and three traces per phase, for $690$ scenarios. Shared edges receive identical hashed failure states when comparing topologies. The experiments also use fixed, nested subsets of this confirmation set: $300$ scenarios for the OneWeb placement comparisons, polar-restriction intervention, and search ablation, and $150$ for the payload and resource sweeps and the Starlink placement tests. Each result below identifies its sample size.

\subsection{Gather Completion and Payload Size}
\label{subsec:eval_main}

\subsubsection{Default workload}
Table~\ref{tab:main_690} compares the topologies on $690$ held-out scenarios per shell, using localized placement, $256$-B payloads, and a $500$-ms deadline. The main result on OneWeb is an improvement in delivery reliability. Under the same six-port budget and gather scheduler, \topomethod{} completes all $690$ tasks on time, compared with $561$ for CircDelay, an increase of $18.7$ percentage points.

For both designs, every task that could deliver all payloads also met the deadline. In the $129$ failed CircDelay scenarios, participants belonged to different connected components. Extending the deadline on these fixed network snapshots would therefore not recover the missing payloads. The result shows the value of evaluating complete gather tasks when selecting generators: the topology with the lower pairwise propagation delay did not provide the higher gather completion rate.

The improvement has a cost in general pairwise delay. \topomethod{} has an orbit-mean pairwise propagation delay of $116.8$~ms, compared with $56.6$~ms for CircDelay. This orbit mean is distinct from the snapshot worst-case delay used in~\eqref{eq:q_delay}. For the evaluated gathers, however, \topomethod{} has a lower ready-conditioned tail time ($234.8$ vs.\ $281.1$~ms) and $37.9\%$ lower mean byte-hop traffic ($67.0\text{k}$ vs.\ $107.9\text{k}$).

Motif and Walker-ext complete $91.9\%$ and $91.6\%$ of the tasks, respectively. \topomethod{} improves these rates by $8.1$--$8.4$ percentage points and uses less than half their mean traffic ($67.0\text{k}$ vs.\ $134.9\text{k}$ and $139.5\text{k}$ byte-hops). Motif and Walker-ext have shorter conditional tail times ($195.6$ and $194.1$~ms), showing that the highest completion rate does not imply the shortest tail among the tasks that each design completes.

The unstructured designs are less reliable over the orbit. Shortest-Link and SA keep the entire OneWeb shell connected at only $50\%$ and $8\%$ of sampled epochs without random outages, and their on-time gather rates are $56.1\%$ and $35.5\%$. A localized task can still finish within one connected fragment of a partitioned shell, explaining why SA's task completion rate exceeds its shell-wide connectivity fraction.

On Starlink, all four structured designs complete every default task on time and remain connected at all sampled outage-free epochs. Their tail times are close: $174.2$~ms for \topomethod{}, $173.2$~ms for CircDelay, $173.8$~ms for Motif, and $173.0$~ms for Walker-ext. \topomethod{} has the lowest mean traffic ($97.8\text{k}$ byte-hops, compared with $102.0\text{k}$, $113.6\text{k}$, and $101.9\text{k}$, respectively). Shortest-Link and SA complete $30.4\%$ and $39.7\%$ of tasks; both also exhibit more than $400$ link-status changes between successive sampled epochs. Thus, the pronounced completion advantage over the structured baselines appears on the polar shell under this default workload.

\begin{table}[t]
\centering
\caption{Default gather comparison ($690$ held-out scenarios per shell, localized placement, $M=64$, $B_z=256$~B, $D=500$~ms). $\Pr[\mathrm{conn.}]$ measures outage-free shell connectivity; $\cvar$ is conditioned on completed tasks. All structured designs have $\bar{W}_{\mathrm{miss}}=0$ here: completed tasks are on time, and disconnected tasks are rejected before transmission. Bold highlights \topomethod{}.}
\label{tab:main_690}
\setlength{\tabcolsep}{2.2pt}
\footnotesize
\resizebox{\columnwidth}{!}{%
\begin{tabular}{llccccc}
\toprule
Shell & Topology & $\Pr[\mathrm{conn.}]$ & Ready & $\elig$ & $\cvar$ & Mean total \\
      &          & (shell) &       & ($500$~ms) & (ms) & byte-hops ($\times 10^3$) \\
\midrule
\multirow{6}{*}{OneWeb}
 & \textbf{\topomethod{}} & \textbf{1.00} & \textbf{1.000} & \textbf{1.000} & 234.8 & \textbf{67.0} \\
 & CircDelay      & 1.00 & 0.813 & 0.813 & 281.1 & 107.9 \\
 & Motif                    & 1.00 & 0.919 & 0.919 & 195.6 & 134.9 \\
 & Walker-ext               & 1.00 & 0.916 & 0.916 & 194.1 & 139.5 \\
 & Shortest-Link            & 0.50 & 0.561 & 0.561 & 335.0 & 88.8 \\
 & SA                       & 0.08 & 0.358 & 0.355 & 463.5 & 45.8 \\
\midrule
\multirow{6}{*}{Starlink}
 & \textbf{\topomethod{}} & \textbf{1.00} & \textbf{1.000} & \textbf{1.000} & 174.2 & \textbf{97.8} \\
 & CircDelay      & 1.00 & 1.000 & 1.000 & 173.2 & 102.0 \\
 & Motif                    & 1.00 & 1.000 & 1.000 & 173.8 & 113.6 \\
 & Walker-ext               & 1.00 & 1.000 & 1.000 & 173.0 & 101.9 \\
 & Shortest-Link            & 1.00 & 0.306 & 0.304 & 450.2 & 156.2 \\
 & SA                       & 0.33 & 0.397 & 0.397 & 385.9 & 120.2 \\
\bottomrule
\end{tabular}}
\end{table}

\subsubsection{Increasing the payload}
\begin{figure}[t]
\centering
\includegraphics[width=0.94\columnwidth]{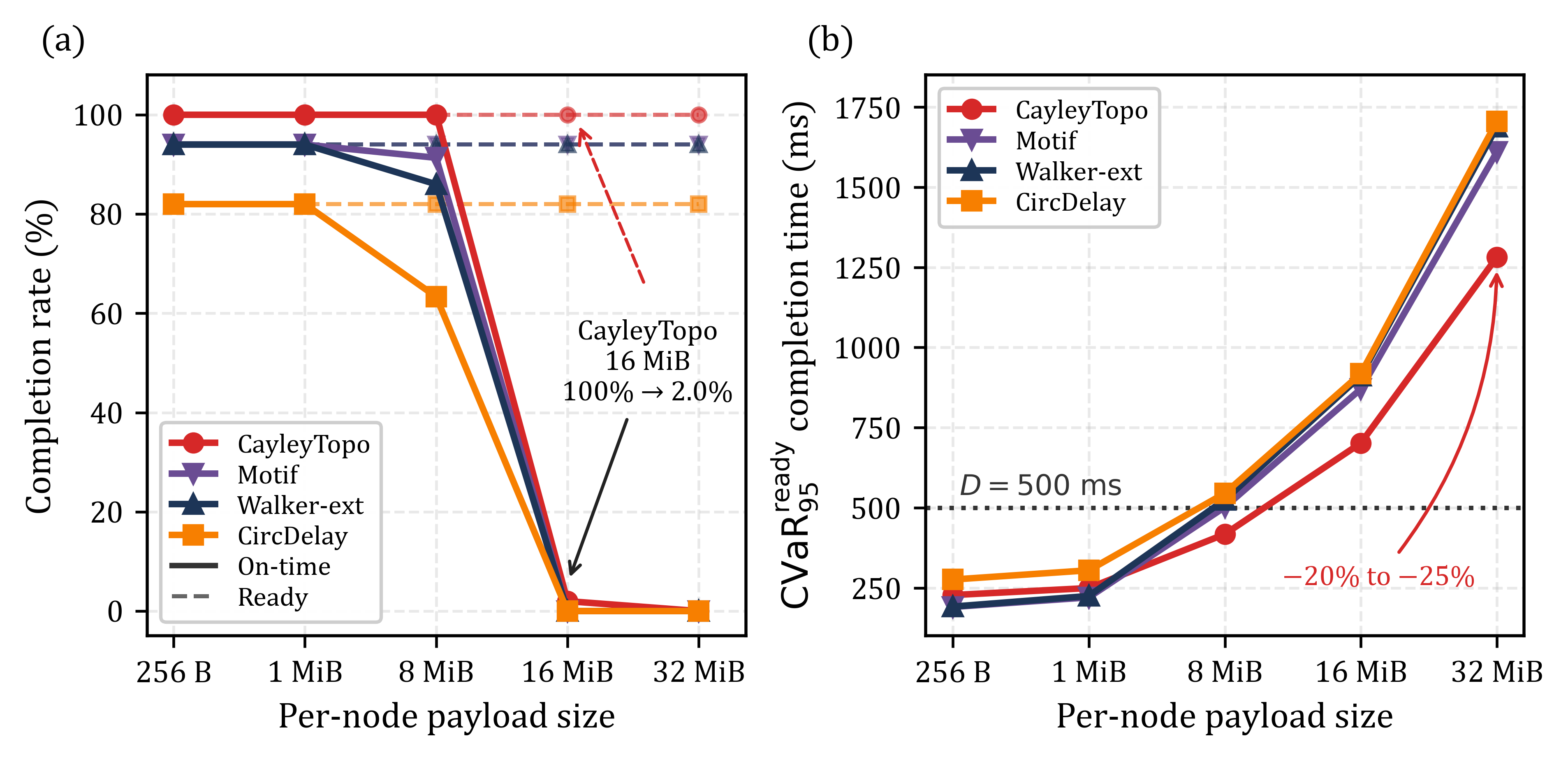}
\caption{Payload size separates delivery from timely completion on OneWeb ($150$ scenarios, $D=500$~ms). (a) Readiness (dashed) and on-time completion (solid). (b) Ready-conditioned tail time. At $16$~MiB, \topomethod{} delivers all payloads in every scenario, but only $2\%$ of tasks meet the deadline.}
\label{fig:ready_timely}
\end{figure}

We next ask whether preserving connectivity is sufficient as the volume of data grows. Figure~\ref{fig:ready_timely} increases each participant's payload from $256$~B to $32$~MiB on $150$ OneWeb confirmation scenarios, keeping the six-port budget and $500$-ms deadline fixed.

Up to $1$~MiB, serialization takes at most $0.84$~ms per hop, and readiness equals on-time completion for the structured designs. At these payload sizes, their failures are caused by inability to deliver all payloads. At $8$~MiB, serialization rises to $6.71$~ms per hop and reachable tasks begin to miss the deadline. CircDelay is ready in $82.0\%$ of scenarios but finishes on time in only $63.3\%$, with a tail time of $545.1$~ms. Walker-ext and Motif are both ready in $94.0\%$ of scenarios, but their on-time rates fall to $86.0\%$ and $91.3\%$, with tail times of $524.7$ and $502.0$~ms. \topomethod{} completes all $150$ tasks on time, with a tail time of $417.6$~ms.

At $16$~MiB, communication time becomes the limiting factor even for \topomethod{}. It still delivers every required payload in every scenario, but only $2.0\%$ of tasks finish within $500$~ms; the three structured baselines complete none on time. Its conditional tail remains lower: $701.8$~ms versus $870.7$--$918.7$~ms at $16$~MiB, and $1{,}282.2$~ms versus $1{,}610.6$--$1{,}705.6$~ms at $32$~MiB. These are reductions of $19.4\%$--$23.6\%$ and $20.4\%$--$24.8\%$, respectively. The topology therefore continues to reduce completion time, but it does not preserve the default deadline at the larger payloads.

\subsection{Understanding the Polar-Shell Results}
\label{subsec:eval_polar}

The analysis in Section~\ref{subsec:polar_mechanism} suggests a specific explanation for the OneWeb results. The latitude cutoff removes cross-plane links, leaving some participants with few alternatives; random outages can then disconnect them from the rest of the task. We examine this explanation in three steps: inspect the selected generators, measure connectivity by latitude, and replay the same scenarios with the cutoff disabled. The participant-level analysis uses $300$ confirmation scenarios, or $19{,}200$ participant observations per topology and condition. Observations within a gather share the same network realization.

\begin{figure*}[t]
\centering
\includegraphics[width=0.90\textwidth]{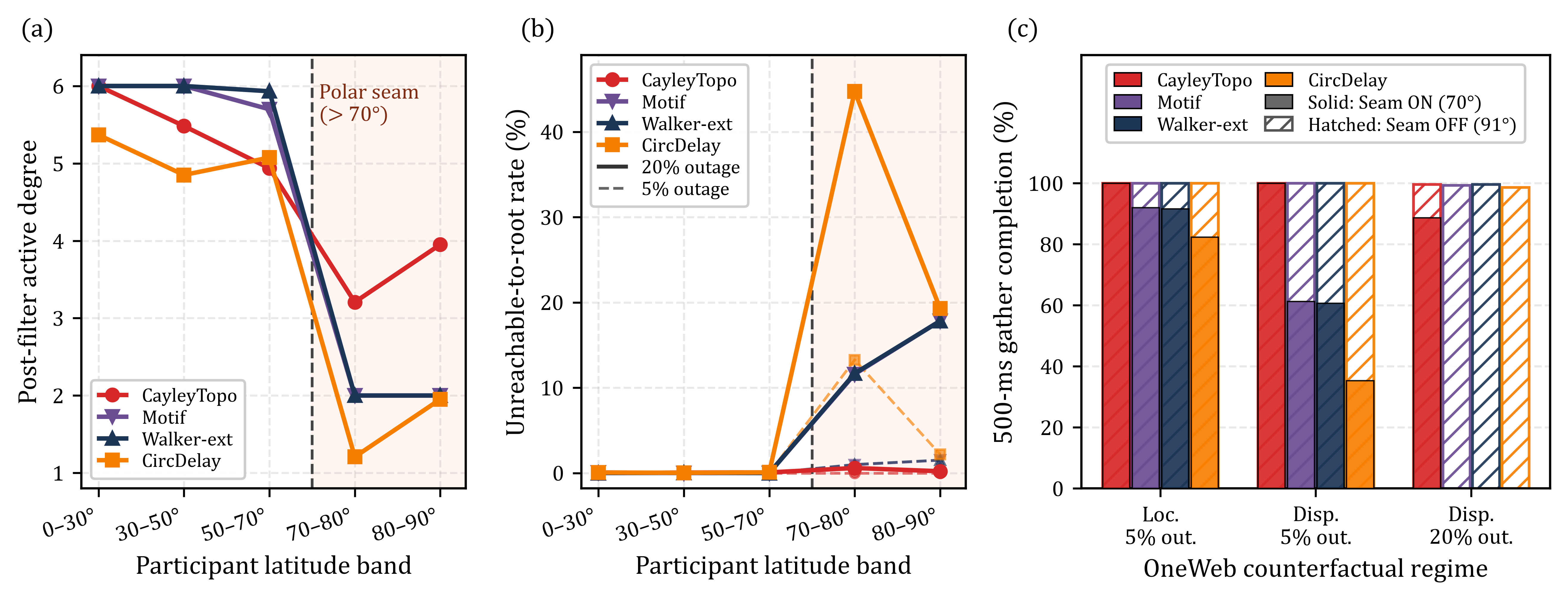}
\caption{Effect of the polar restriction on OneWeb ($300$ scenarios). (a) Geometrically available degree by latitude under dispersed placement. (b) Participant unreachability at $5\%$ (dashed) and $20\%$ (solid) outage. (c) Completion with the restriction disabled ($\phi_{\max}=91^\circ$, hatched). At $5\%$ outage, removing the restriction eliminates the observed completion gap.}
\label{fig:polar_causal}
\end{figure*}

\subsubsection{Connections retained near the poles}
On OneWeb, CircDelay selects $\{1,36,67\}$. Since $Q=36$, both additional generators create only cross-plane links. Above the latitude cutoff, only the non-wrapping links of the generator $1$ remain. Equation~\eqref{eq:polar_deg_mean} gives a slot-averaged degree of $2(1-1/36)=1.94$, with degree $1$ at the plane's index boundaries. Walker-ext and Motif retain two within-plane ring neighbors in the polar region. Their additional cross-plane connections are also disabled there. These statements concern each design's indexing: the circulant slot-average formula is not applied to the product-grid designs.

\topomethod{} selects $\{1,3,33\}$. Adding generator $3$ to the backbone increases the slot-averaged degree by $2(1-3/36)=1.83$, from $1.94$ to $3.78$. Generator $33=Q-3$ provides mainly cross-plane connections: $91.7\%$ of its edges enter the next plane with a slot shift of $-3$. The remaining $8.3\%$ stay in the same plane, spanning a $30^\circ$ arc with a chord length of about $3.92$~Mm, within the range limit. These links add another $0.17$ to the slot average, bringing it to $3.94$.

These extra links reduce exposure to individual outages. A participant with four geometrically available links is isolated with probability $p_{\mathrm{out}}^4$, compared with $p_{\mathrm{out}}^2$ for one with two. This calculation applies to individual degrees; the actual risk across participants depends on their full degree distribution. Skip links also provide alternative routes around some failures within a plane, as illustrated in Fig.~\ref{fig:polar_mechanism}.

\begin{figure}[t]
\centering
\includegraphics[width=\columnwidth]{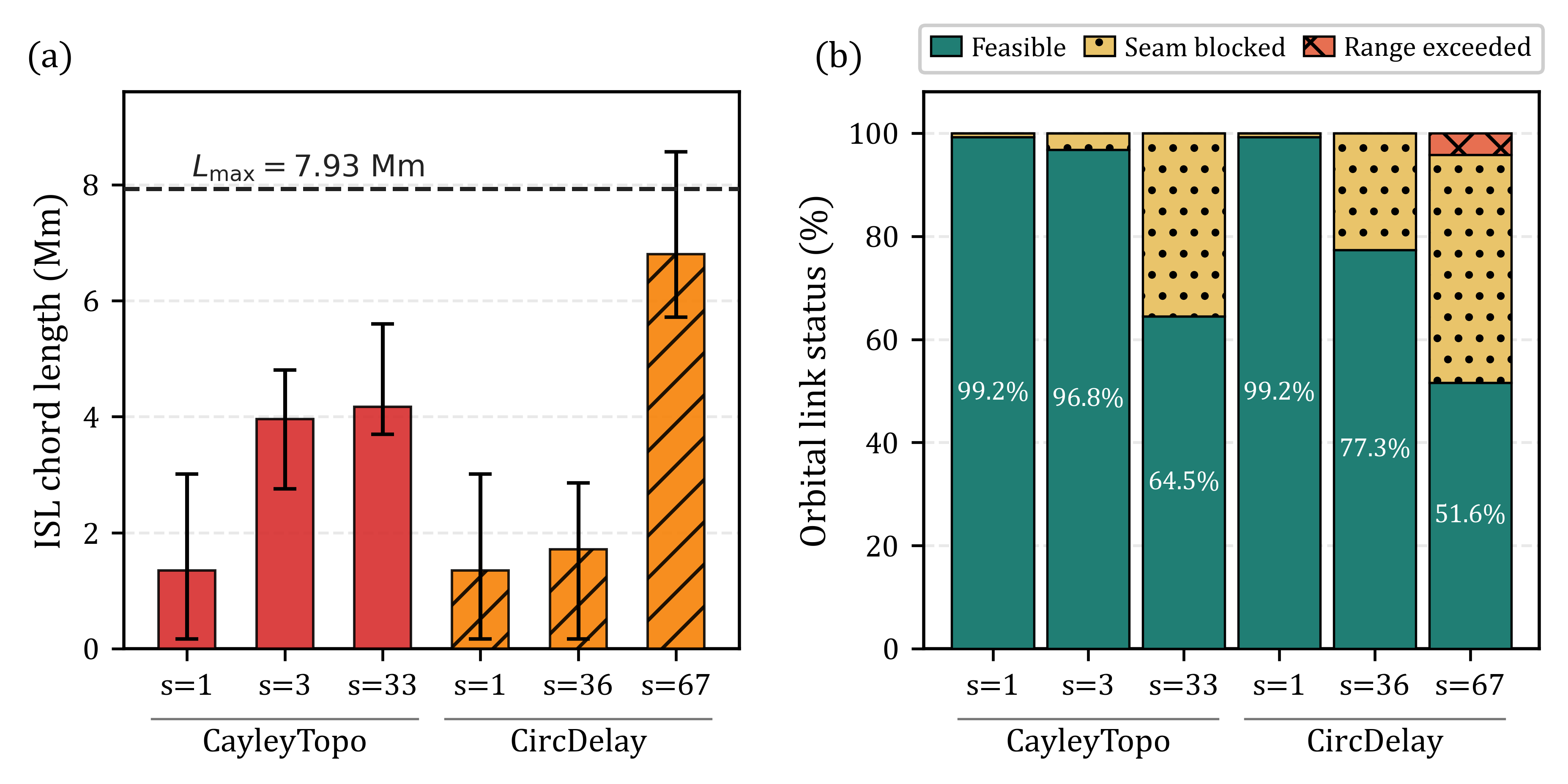}
\caption{Availability of the selected generators on OneWeb ($64$ orbital samples). (a) Link lengths, showing means and ranges. (b) Link-status breakdown. The generators in \topomethod{} have no observed range violations, while their polar blockage differs.}
\label{fig:gen_geometry}
\end{figure}

Figure~\ref{fig:gen_geometry} checks the physical availability of each selected generator over $64$ orbital samples. Generator $67$ in CircDelay creates links across one or two plane boundaries and reaches a maximum length of $8.57$~Mm. Range violations account for $4.15\%$ of its link states and polar restrictions for another $44.21\%$, leaving $51.6\%$ available. None of the generators in \topomethod{} violates the range limit in these samples. Generator $3$ reaches at most $4.80$~Mm and is available in $96.8\%$ of states; its $3.2\%$ polar blockage occurs on the links that cross a plane boundary. Generator $33$ reaches at most $5.60$~Mm and is available in $64.5\%$ of states. The selected generators thus provide different combinations of within-plane redundancy and cross-plane reach.

\subsubsection{Participant connectivity by latitude}
Figure~\ref{fig:polar_causal}(a) groups participants into five absolute-latitude bands: $0$--$30^\circ$, $30$--$50^\circ$, $50$--$70^\circ$, $70$--$80^\circ$, and $80$--$90^\circ$. Under dispersed placement, all four designs retain mean geometrically available degrees of $4.85$--$6.00$ below $70^\circ$. The corresponding participant unreachability in Fig.~\ref{fig:polar_causal}(b) is $0.00\%$--$0.07\%$, even at a $20\%$ outage rate. The differences are concentrated above the cutoff:
\begin{itemize}[leftmargin=*,itemsep=1pt,topsep=2pt]
\item \emph{Walker-ext and Motif} retain geometrically available degree $2.00$. After outages, their mean degrees are $1.91$ at $5\%$ outage and $1.60$ at $20\%$. Participant unreachability rises to $1.0\%$--$1.5\%$ and $11.6\%$--$17.8\%$, respectively.
\item \emph{CircDelay} has mean degrees of $1.21$ in the $70$--$80^\circ$ band and $1.95$ in the $80$--$90^\circ$ band under dispersed placement. The low values reflect the degree-$1$ boundary slots described in Proposition~\ref{prop:polar_degree}. Unreachability in the lower polar band reaches $13.26\%$ at $5\%$ outage and $44.73\%$ at $20\%$; in the upper band it reaches $19.30\%$ at $20\%$ outage. Under localized placement, the corresponding mean degrees are $1.90$ and $1.99$, with a pooled polar mean of $1.94$.
\item \emph{\topomethod{}} retains mean degrees of $3.21$--$3.95$ across the two polar bands under dispersed placement, and $3.90$--$3.99$ under localized placement. We observe no unreachable participants at $5\%$ outage in either placement. At $20\%$ outage, dispersed unreachability is $0.59\%$ in the lower polar band and $0.21\%$ in the upper band. Its pooled polar rate is $0.29\%$, compared with $16.5\%$ for Walker-ext/Motif and $24.8\%$ for CircDelay.
\end{itemize}
The pooled localized polar degree of \topomethod{} is $3.94$, close to the slot average derived above. The dispersed results also show why that slot average must not be treated as the degree of every sampled polar group: the latitude and slot composition of the participants changes the observed mean.

\subsubsection{Removing the polar restriction}
The latitude breakdown locates the failures but does not by itself isolate their cause. We therefore replay the same $300$ OneWeb scenarios with the cutoff set to $91^\circ$, disabling the polar restriction while preserving the range limit, participant sets, and hashed outage realizations. Figure~\ref{fig:polar_causal}(c) reports the changes.

At $5\%$ outage under localized placement, CircDelay rises from $82.3\%$ to $100.0\%$ completion, Walker-ext from $91.7\%$ to $100.0\%$, and Motif from $92.0\%$ to $100.0\%$. \topomethod{} remains at $100.0\%$. The same pattern holds under dispersed placement: CircDelay rises from $35.3\%$, Walker-ext from $60.7\%$, and Motif from $61.3\%$, all to $100.0\%$. Removing this single model constraint eliminates the observed completion gaps at the default outage rate.

At $20\%$ outage under dispersed placement, the restriction has an even larger effect. With it enabled, \topomethod{} completes $266/300$ tasks ($88.7\%$), while the three structured baselines complete none. With it disabled, completion rises to $99.7\%$ for \topomethod{}, $98.7\%$ for CircDelay, $99.7\%$ for Walker-ext, and $99.3\%$ for Motif. A small difference remains at this higher outage rate. Together, these replays identify the modeled polar restriction as the main source of the completion gap in the tested scenarios.

\subsubsection{Comparing the reliability bound with simulation}
\begin{figure}[t]
\centering
\includegraphics[width=0.96\columnwidth]{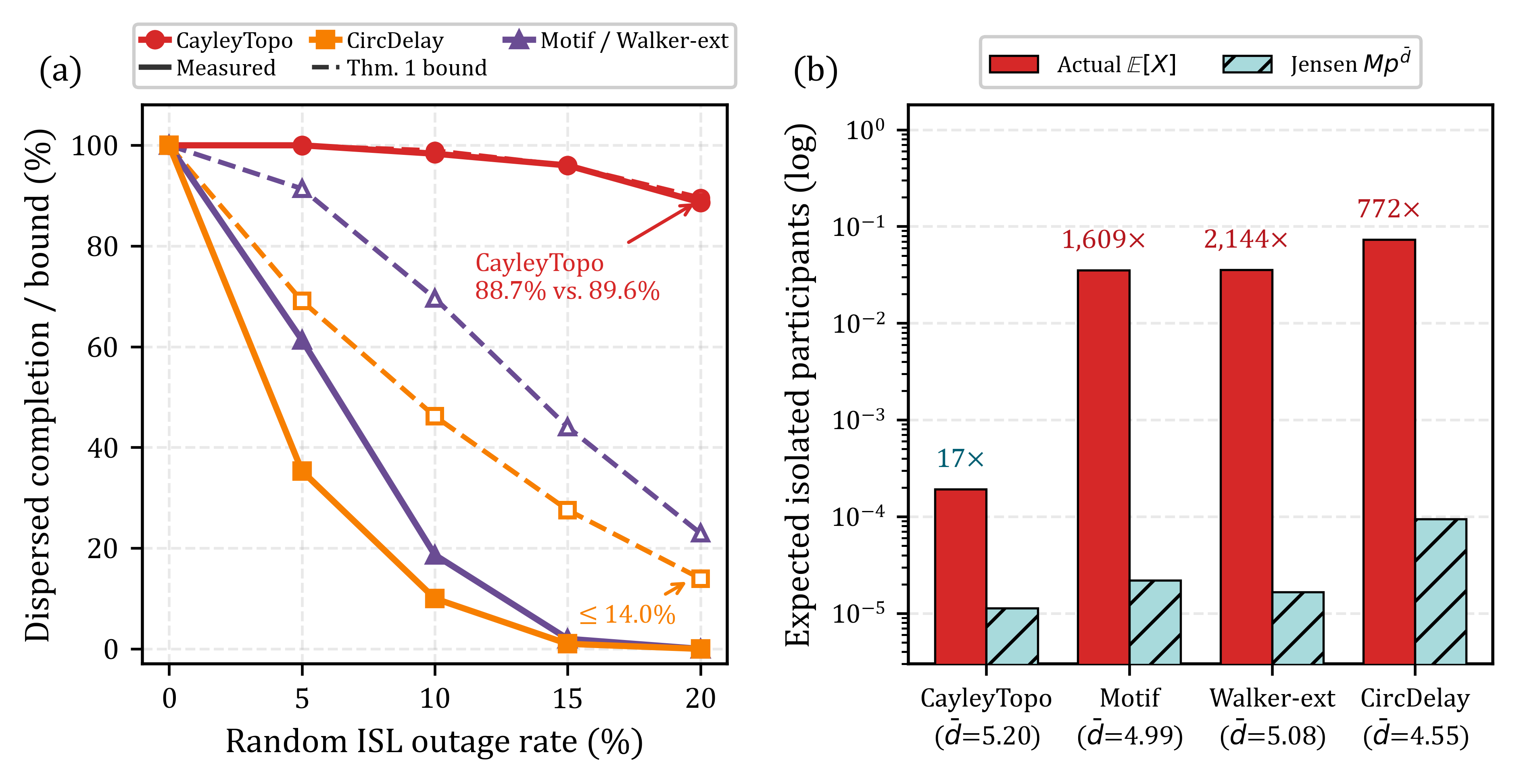}
\caption{Isolation analysis and simulation on OneWeb ($300$ scenarios, $D=500$~ms). (a) Dispersed empirical completion (solid) and the independent-set bound $\overline P_{\mathrm{IS}}$ (dashed). (b) Expected participant isolation and degree heterogeneity under localized placement at $5\%$ outage.}
\label{fig:reliability_bound}
\end{figure}

We next examine whether the isolation analysis in Theorem~\ref{thm:reliability_bound} captures the observed reliability differences. Figure~\ref{fig:reliability_bound} uses the $300$-scenario OneWeb set and constructs an independent set by considering participants in increasing degree order.

Under dispersed placement, the bound and the empirical completion rate for \topomethod{} differ by at most $0.9$ percentage points over the tested outage rates. The bound and measured rate are, respectively, $99.9\%$ and $100.0\%$ at $5\%$ outage, $98.9\%$ and $98.3\%$ at $10\%$, $96.0\%$ and $96.0\%$ at $15\%$, and $89.6\%$ and $88.7\%$ at $20\%$. The theorem bounds a probability, whereas the measured rate is a finite-sample outcome; a small empirical excess over the bound does not contradict the theorem.

The bound is less tight for the other designs. At $20\%$ outage, the reported independent-set bounds are at most $22.9\%$ for Walker-ext and Motif, which agree to four decimal places, and $14.0\%$ for CircDelay. These bounds apply independently of the routing and scheduling policy, yet observed completion is zero. As discussed in Remark~\ref{rem:bound_tightness}, the bound omits disconnection of groups of satellites that remain connected internally. Such failures are consistent with the larger gaps for the designs that retain chains of degree-$2$ polar satellites. The bound also does not account for missed deadlines.

Figure~\ref{fig:reliability_bound}(b) examines the importance of unequal participant degrees. Under localized placement and $5\%$ outage, the reported mean degrees of Walker-ext, Motif, and \topomethod{} are similar: $5.08$, $4.99$, and $5.20$. Their uniform-degree reference values are on the order of $10^{-5}$ expected isolated participants per task. The actual degree profiles produce much larger differences: the expected counts are $0.0356$ for Walker-ext, $0.0354$ for Motif, and $0.0002$ for \topomethod{}. The reported heterogeneity ratios $\rho_{\mathrm J}$ are $2{,}144$, $1{,}609$, and $17$, respectively. CircDelay has an expected count of $0.0731$ and a ratio of $772$. These results support the analytical finding that similar average degrees can conceal very different exposure to isolation. For the reported ratios, the numerator and denominator of~\eqref{eq:jensen_ratio} are summed separately over the 300 scenarios before taking their ratio.

\begin{rem}[Other network properties]
\label{rem:orbit_tradeoff}
Across $24$ OneWeb orbital samples, \topomethod{} retains $86.9\%$ of provisioned edges, compared with $76.4\%$ for CircDelay, $85.0\%$ for Walker-ext, $83.4\%$ for Motif, and $61.5\%$--$62.0\%$ for Shortest-Link/SA. Its mean number of link activations or deactivations between consecutive samples is $111.1$, compared with $289.5$, $215.8$, and $215.9$ for the three structured baselines, a reduction of approximately $49\%$--$62\%$.

Other graph metrics do not rank the designs identically. Active algebraic connectivity, a spectral measure of graph connectedness, is $\lambda_2^{\mathrm{act}}=0.052$ for \topomethod{}, $0.030$ for Walker-ext, $0.040$ for Motif, $0.000$ for Shortest-Link/SA, and $0.131$ for CircDelay. Thus, the highest value of this aggregate metric does not identify the design with the highest gather completion rate. Under the inter-city gravity-traffic model~\cite{krings2009urban}, \topomethod{} also has a lower peak-to-mean load ratio: $52.2$ on OneWeb and $194.6$ on Starlink, compared with baseline ranges of $56.7$--$332.6$ and $238.8$--$660.0$. These measurements describe additional properties of the selected topologies; gather completion remains the design objective.
\end{rem}

\subsection{Robustness and Search Components}
\label{subsec:eval_generalization}

\subsubsection{Unseen participant placements}
The generators for \topomethod{} are selected using only localized validation tasks. To test transfer to other placements, we keep those generators fixed and evaluate random and dispersed participants. Table~\ref{tab:placement} uses $300$ held-out OneWeb scenarios and $150$ held-out Starlink scenarios per placement.

On OneWeb at $D=500$~ms, \topomethod{} completes every task in all three placements. Under random placement, CircDelay completes $68.0\%$, and Walker-ext and Motif each complete $86.3\%$. Under dispersed placement, their rates fall to $35.3\%$, $60.7\%$, and $61.3\%$, respectively. The selected topology therefore retains its completion advantage when participants are distributed differently from those used in the search.

On Starlink, all four structured designs again complete every task at $500$~ms. At a tighter $200$-ms deadline, \topomethod{}, CircDelay, and Motif still complete every tested task. Walker-ext falls to $89.3\%$ under random placement and $70.7\%$ under dispersed placement. Motif has a slightly shorter dispersed tail time than \topomethod{}. These results reinforce the distinction between the two shells: the strongest reliability advantage of the selected within-plane skips occurs where the polar restriction applies.

\begin{table}[t]
\centering
\caption{Completion with fixed generators under different participant placements. OneWeb uses $300$ scenarios per placement at $500$~ms. Starlink uses $150$ scenarios per placement; each entry gives completion at $200$~ms / $500$~ms.}
\label{tab:placement}
\setlength{\tabcolsep}{2.4pt}
\footnotesize
\resizebox{\columnwidth}{!}{%
\begin{tabular}{llcccc}
\toprule
Shell & Placement & \topomethod{} & CircDelay & Walker-ext & Motif \\
\midrule
\multirow{3}{*}{OneWeb}
 & Localized & \textbf{1.000} & 0.823 & 0.917 & 0.920 \\
 & Random    & \textbf{1.000} & 0.680 & 0.863 & 0.863 \\
 & Dispersed & \textbf{1.000} & 0.353 & 0.607 & 0.613 \\
\midrule
\multirow{3}{*}{\shortstack[l]{Starlink\\($200$/$500$~ms)}}
 & Localized & \textbf{1.000}/1.000 & 1.000/1.000 & 1.000/1.000 & 1.000/1.000 \\
 & Random    & \textbf{1.000}/1.000 & 1.000/1.000 & 0.893/1.000 & 1.000/1.000 \\
 & Dispersed & \textbf{1.000}/1.000 & 1.000/1.000 & 0.707/1.000 & 1.000/1.000 \\
\bottomrule
\end{tabular}}
\end{table}

\subsubsection{Port budget, outages, and concurrent terminals}
\begin{figure}[!t]
\centering
\includegraphics[width=0.90\columnwidth]{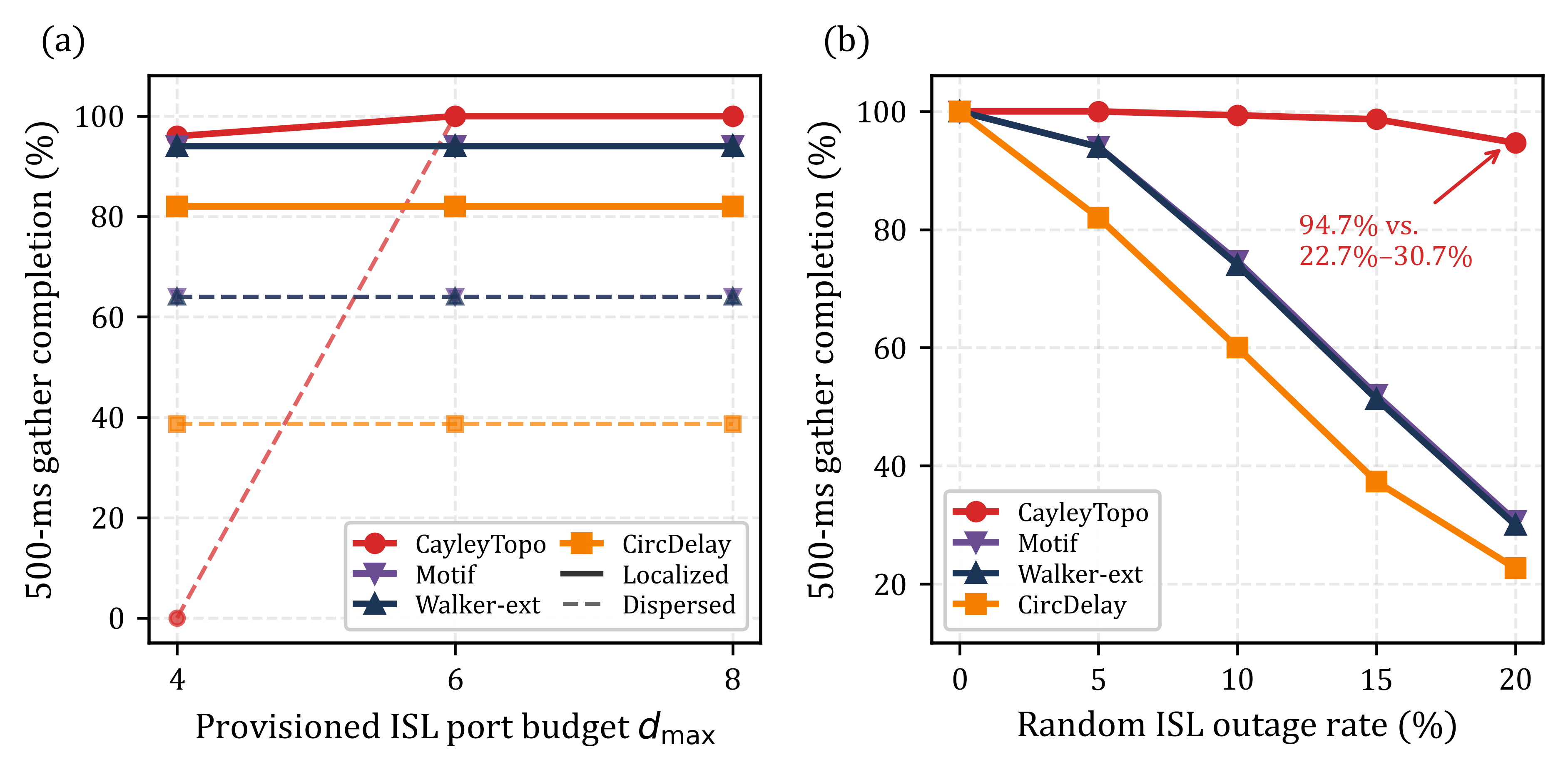}
\caption{Port allocation and outage tolerance on OneWeb ($150$ scenarios, $D=500$~ms). (a) Four, six, and eight ports under localized (solid) and dispersed (dashed) placement. (b) Outage rates under localized placement. \topomethod{} completes every tested task at six ports in both placements and retains $94.7\%$ localized completion at $20\%$ outage.}
\label{fig:stress_scaling}
\end{figure}

Figure~\ref{fig:stress_scaling}(a) varies the provisioned budget from four to eight ports on $150$ OneWeb scenarios. The compared Walker-ext, Motif, and CircDelay designs use additional ports for cross-plane links. Their completion rates remain unchanged in this experiment: $94.0\%$, $94.0\%$, and $82.0\%$ under localized placement, and $64.0\%$, $64.0\%$, and $38.7\%$ under dispersed placement. The additional links do not remain available at polar participants.

The \topomethod{} designs show why both within-plane alternatives and cross-plane reach are needed. At four ports, $\{1,5\}$ achieves $96.0\%$ localized completion with $85.3\text{k}$ mean byte-hops. For dispersed groups, however, only its boundary-crossing links connect different planes: readiness is $74.0\%$, but no task meets the deadline, and the tail time is $1{,}705.3$~ms. At six ports, $\{1,3,33\}$ provides an additional cross-plane route pattern and completes all $150$ tasks in both placements. At eight ports, $\{1,2,5,33\}$ again completes every task in both placements, while localized traffic falls to $50.6\text{k}$ byte-hops; its localized tail time is $254.3$~ms. More ports can improve the design, but their allocation determines which tasks benefit.

Figure~\ref{fig:stress_scaling}(b) increases the outage probability from zero to $20\%$ for localized tasks on the $150$-scenario set. All four structured designs complete every task without random outages. At $20\%$ outage, completion falls to $30.7\%$ for Motif, $30.0\%$ for Walker-ext, and $22.7\%$ for CircDelay. \topomethod{} completes $94.7\%$, retaining a substantial advantage under the more severe outage model.

We separately vary $\bterm\in\{2,3,4,6\}$ at six provisioned ports and $5\%$ outage. \topomethod{} completes every default task even with two concurrent terminals, while its tail time decreases from $341.2$~ms at two terminals to $194.7$~ms at six. Walker-ext and Motif remain at $94.0\%$ completion and CircDelay at $82.0\%$ across these terminal budgets. For the small default payload, concurrency affects completion time without removing the connectivity-related failures of the baselines.

\subsubsection{Tail-based choices and single-swap refinement}
\begin{figure}[!tb]
\centering
\includegraphics[width=0.92\columnwidth]{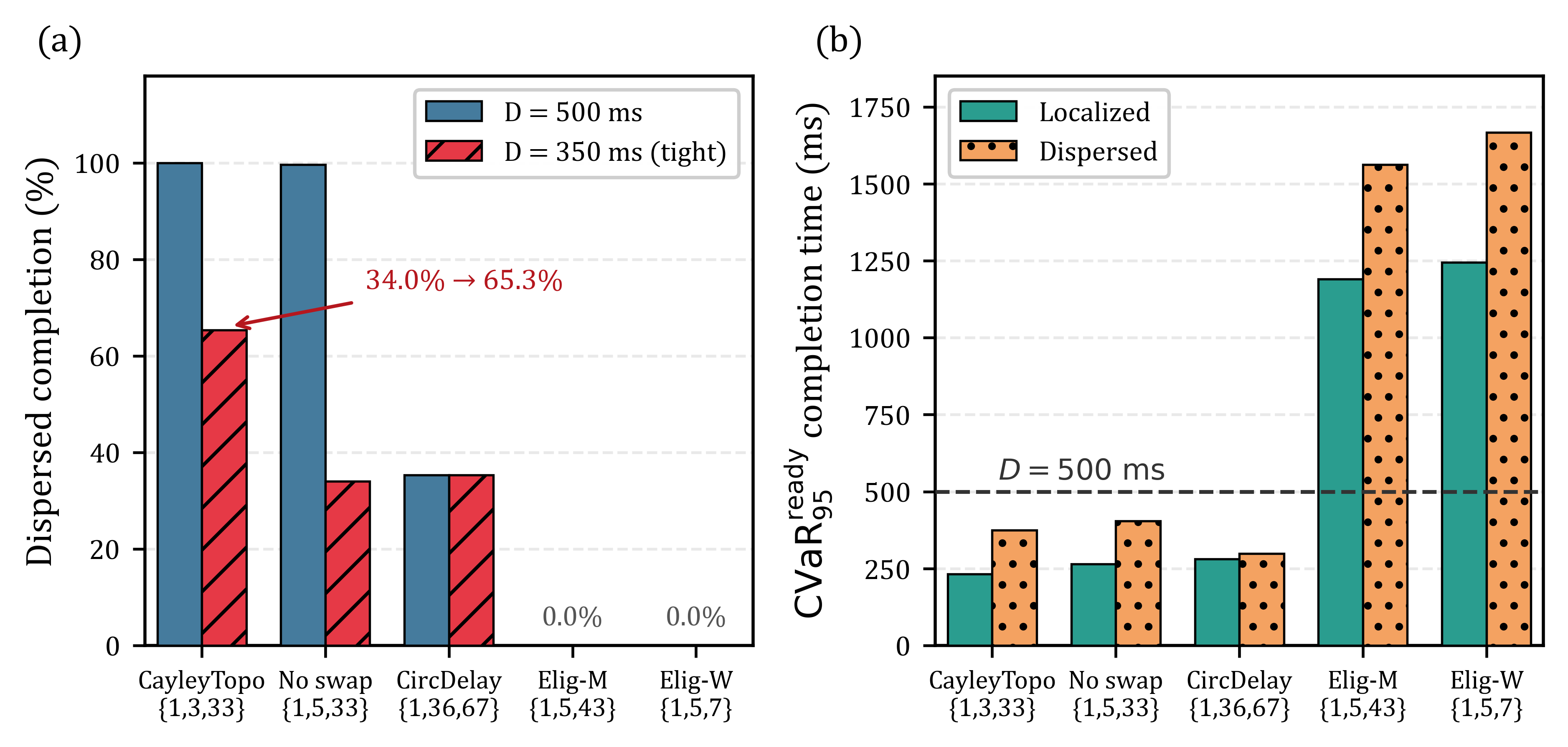}
\caption{Effect of search choices on OneWeb ($300$ scenarios, $5\%$ outage). (a) Dispersed completion at $350$ and $500$~ms. (b) Ready-conditioned tail completion time. Single-swap refinement raises dispersed $350$-ms completion from $34.0\%$ to $65.3\%$.}
\label{fig:ablation_1swap}
\end{figure}

Finally, we examine how the search decisions affect the selected topology. Figure~\ref{fig:ablation_1swap} uses $300$ OneWeb confirmation scenarios to compare the full method, the greedy construction without refinement, and alternative candidates tied on validation completion.

At the second addition step, $28$ of $76$ candidates complete all $70$ validation tasks on time. The tail criterion selects the greedy set $\{1,5,33\}$. Two other tied candidates, $\{1,5,43\}$ and $\{1,5,7\}$, perform much worse on the held-out tasks: localized tail time increases from $264.6$~ms to $1{,}190.3$--$1{,}244.1$~ms, and dispersed completion at $500$~ms falls from $99.7\%$ to zero. These examples show that identical validation completion rates can conceal substantial performance differences on other tasks, giving a role to the secondary tail criterion.

Single-swap refinement then changes $\{1,5,33\}$ to $\{1,3,33\}$. The search inspects $150$ neighbors and the incumbent in $275$~s. Generator $5$ had been selected because $\{1,5\}$ outperformed $\{1,3\}$ at four ports; after adding generator $33$, replacing $5$ with $3$ improves the six-port design.

The improvement is most visible under a tighter deadline. At $350$~ms with dispersed participants and $5\%$ outage, completion rises from $34.0\%$ to $65.3\%$. Under localized placement at $500$~ms, it rises from $299/300$ to $300/300$. Localized tail time falls by $12.2\%$, from $264.6$ to $232.2$~ms, and dispersed traffic falls by $9.5\%$, from $198.5\text{k}$ to $179.6\text{k}$ byte-hops. At $20\%$ outage, the dispersed $350$-ms rate rises from $12.7\%$ to $46.0\%$. For localized tasks at the default deadline on the same $300$-scenario set, refinement raises completion from $93.7\%$ to $95.7\%$, compared with $25.3\%$--$33.7\%$ for the structured baselines. Revisiting one early choice therefore improves both traffic efficiency and completion on the harder tasks.

\begin{rem}[Search sensitivity and scope]
\label{rem:scope}
Repeating Stage 1 on six disjoint validation draws gives full validation completion on every draw. Three select $\{1,5,33\}$; the others select $\{1,6,33\}$, $\{1,6,31\}$, and $\{1,6,36\}$. The selected generators vary, while retaining a similar combination of within-plane skips and connections between planes.

The results also have a task-size limit. Replaying the full schedules for $\Mtask\in\{16,64,256\}$ gives only $19.9\%$ on-time completion at $\Mtask=256$ on OneWeb under the $500$-ms deadline, while the tested Starlink tasks remain fully on time. Larger groups may therefore require a different communication organization, such as hierarchical gathering; this evaluation does not test that alternative.

The experiments use a modeled $50$-ms computation time, a fixed circulant design space, and the same gather scheduler throughout topology selection. They establish performance within this simulation setting, including its link-availability and independent-outage models. Measurements on flight hardware, other scheduling policies, and dynamic changes to the provisioned topology remain outside the evaluation.
\end{rem}
\section{Conclusion}
\label{sec:conclusion}

This paper developed \topomethod{} and evaluated how topology choices affect the timely completion of satellite gather tasks. The results show that efficient individual exchanges do not necessarily translate into dependable collective execution. The value of connectivity depends on the coordinated work it enables across changing operating conditions. Topology therefore helps define the computing architecture itself: which distributed resources can be used together and which services the constellation can reliably deliver.

This perspective raises a broader question: how should a constellation's communication structure and the organization of its computation be designed together? An important next step is to characterize the combinations of task placement, group size, and connectivity that support dependable completion under concurrent workloads and measured link conditions.

As satellite populations expand and computational demands grow, a constellation's practical capability will increasingly depend on how effectively its resources cooperate. Network design must therefore enter the planning of orbital computing services from the outset. \topomethod{} offers a concrete foundation for this direction, linking the choice of inter-satellite connections to the coordinated work that future constellations are expected to accomplish.

\bibliographystyle{IEEEtran}
\bibliography{references}

\end{document}